\documentclass[aps,prr,showpacs,preprintnumbers,twocolumn,superscriptaddress]{revtex4-2}
\usepackage{amsmath,amssymb}
\usepackage{bm}
\usepackage{upgreek}
\usepackage{comment}
\usepackage{mathrsfs}
\usepackage{graphicx}
\usepackage{multirow} 
\usepackage{braket}
\usepackage{comment, verbatim}
\usepackage{physics}
\usepackage{enumitem}
\usepackage{mathbbol}
\usepackage{booktabs}
\usepackage{gensymb}
\usepackage{mathtools, amsmath}
\usepackage[normalem]{ulem}
\usepackage{color, xcolor}
\usepackage[colorlinks,bookmarks=true,citecolor=blue,linkcolor=red,urlcolor=blue]{hyperref}
\usepackage{hyperref}

\usepackage{pifont}

\newcommand{\br}{\bm{r}}

\usepackage{subfigure}

\DeclareMathOperator{\Pf}{Pf}

\begin{document}

\title{Probing three-body correlations in a quantum Hall fluid}

\author{Sahana Das}
\affiliation{Department of Physics, University of Z{\"u}rich, Winterthurerstrasse 190, 8057 Z{\"u}rich, Switzerland}
\author{Glenn Wagner}
\affiliation{Institute for Theoretical Physics, ETH Z{\"u}rich, 8093 Z{\"u}rich, Switzerland}
\author{Tomasz Smoleński}
\affiliation{Department of Physics, University of Basel, Klingelbergstrasse 82, 4056 Basel, Switzerland}
\author{Ajit Srivastava}
\affiliation{Department of Quantum Matter Physics, University of Geneva, 24 Quai Ernest-Ansermet, 1211 Geneva, Switzerland}
\affiliation{Geneva Quantum Centre, University of Geneva, Geneva, Switzerland}
\author{Titus Neupert}
\affiliation{Department of Physics, University of Z{\"u}rich, Winterthurerstrasse 190, 8057 Z{\"u}rich, Switzerland}

\begin{abstract}
 Recent experimental advances have opened up the prospect of measuring multi-particle correlation functions in quantum Hall fluids. Local optical probes can measure the charge density at different points and the correlations between them. To study this problem theoretically, we use Monte Carlo sampling of model states to compute the two- and three-body correlation functions of several well-known quantum Hall fluids to ask what can be learned about the state from such measurements, in particular about its characteristic clustering properties. We establish a specific ratio of correlation functions as a useful probe of the three-body correlations. This allows us to distinguish states with purely two-body exclusion statistics, such as the Laughlin state, from states with three-body exclusion statistics, such as the Moore--Read state.
\end{abstract}

\maketitle

\section{Introduction}

The fractional quantum Hall (FQH) fluid is an example of a topologically ordered system. One of the defining features of topological order is the absence of a local order parameter. Unlike symmetry-broken phases in the Landau paradigm, where local measurements can be used to identify the type of ordered phase, topological order requires more subtle probes. Topological order has three characteristics: a topological ground-state degeneracy, fractionalized excitations, and long-range entanglement. Out of those, the fractionalized charge is the most straightforward to measure, e.g.,~using shot noise~ \cite{DEPICCIOTTO1998395,Saminadayar}. However, different topological orders may have the same fractional charge and shot noise measurements are plagued by the requirement of a clean edge with a quantum point contact.

A complementary route to non-local observables is provided by multi-point measurements of density correlations. Recent experimental advances have demonstrated that ensembles of localized optical emitters can serve as a non-invasive electrometer for a nearby two-dimensional electron liquid: each emitter's own charge state is electrostatically coupled to the local density of the liquid it probes~\cite{Li2021}. Excitonic sensing has recently been demonstrated~\cite{Popert2022} for a conventional Landau-level fractional quantum Hall state, where Rydberg excitons in a transition metal dichalcogenide (TMD) monolayer placed next to graphene sense the compressibility of the FQH state with diffraction-limited spatial resolution.

Realizing this as a genuine multi-point probe of correlations requires not a single sensor but an array of spatially resolved emitters. Individual emitters occur naturally at random locations in such heterostructures, and tip-based techniques can now locate them with few-nm precision, reading out ensembles of several emitters simultaneously~\cite{Lyu2026}. In this work we exploit this capability to consider several such probes, positioned at different locations $\br_i$ in a layer adjacent to the fractional quantum Hall liquid, which together give access not just to the local density but to its two- and three-point correlations $g_2(\br_1,\br_2)=\langle\rho(\br_1)\rho(\br_2)\rangle/\bar\rho^2$ and $g_3(\br_1,\br_2,\br_3)=\langle\rho(\br_1)\rho(\br_2)\rho(\br_3)\rangle/\bar\rho^3$, where $\bar\rho=\langle\rho(\br)\rangle$ is the average electron density.

Quantum Hall states can be characterized by their distinct clustering properties. These are particularly transparent for model wavefunctions. For example, the Laughlin state vanishes with a characteristic power when two particles approach one another \cite{Laughlin1983}, while the Moore–Read state is characterized by a three-particle clustering condition \cite{MOORE1991362,Wojs2005}. More generally, these clustering properties can be formulated in terms of generalized exclusion rules that constrain the allowed local occupation patterns and are encoded in a dominant root partition. For a broad class of model quantum Hall states, including the Laughlin, Moore–Read, and Read–Rezayi states, the clustering condition together with the corresponding root partition uniquely specifies a Jack polynomial and thereby the full many-body wavefunction \cite{Bernevig2008}. In this sense, seemingly local constraints on the clustering of a few particles can encode the global many-body state. Conversely, the clustering structure leaves characteristic signatures in few-particle correlation functions, suggesting that measurements of such correlations can provide detailed information about the underlying quantum Hall state.

Quantum Hall states such as the non-Abelian Moore–Read state are characterized by a three-body clustering property that cannot in general be inferred from $g_2(\br_1,\br_2)$ alone. It is therefore interesting to go further and also measure the three-body correlation function $g_3(\br_1,\br_2,\br_3)$. The question we ask is: What can we learn about a quantum Hall state by measuring $g_2$ and $g_3$?

To study this question, we use Monte Carlo sampled model wavefunctions and compute $g_2$ and $g_3$ for a range of commonly studied quantum Hall states such as the Laughlin and Moore--Read states. In particular, we find that certain ratios of $g_2$ and $g_3$ can act as fingerprints of the correlations of the quantum Hall state. 

The recent experimental discovery \cite{Cai2023signatures,Zeng2023thermodynamic,Wang2025Hidden,Xu2023observation,Park2025Ferromagnetism,Ji2024Local,redekop2024directmagneticimagingfractional,Anderson2024Trion} of fractional Chern insulators (FCIs)---quantum Hall phases at zero magnetic field \cite{Neupert2011,Regnault2011,Sheng2011}---in moiré materials has heralded a new era in FQH physics. 
It added a distinct route to microscopic realizations of the topological order in fractional quantum liquids. Our considerations apply equally to the conventional fractional quantum Hall states -- in graphene, say, -- as to the FCIs in moiré heterostructures.

\section{Experimental setup}

\begin{figure}
    \centering
    \includegraphics[width=\linewidth]{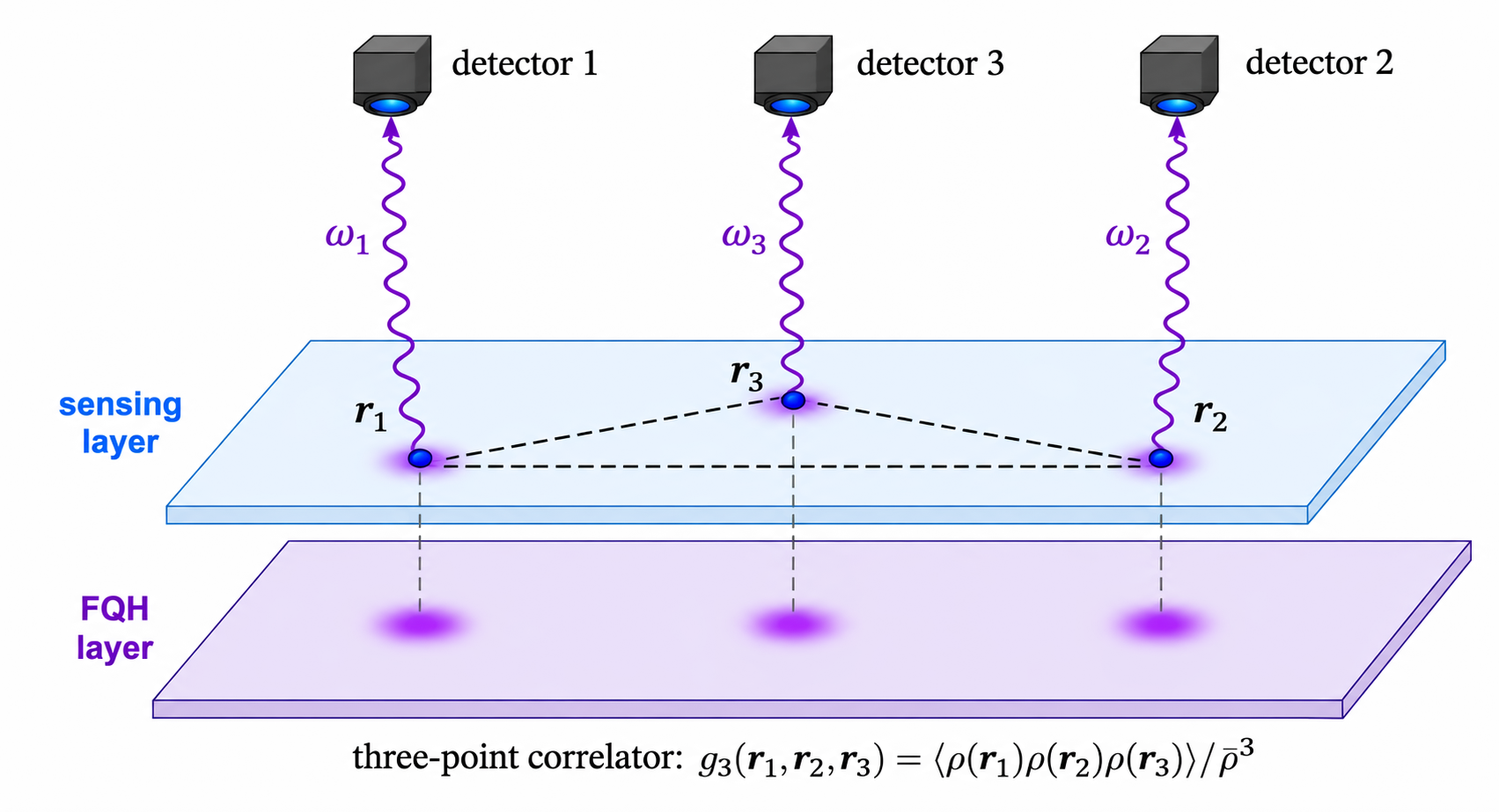}
    \caption{\textbf{Schematic of an exciton-based quantum sensor for probing FQH states.} An upper ``exciton sensing layer'' hosts spatially separated excitons at positions $r_1$, $r_2$, and $r_3$. These excitons couple to the underlying fractional quantum Hall (FQH) fluid layer. Upon recombination, the excitons emit photons with corresponding frequencies $\omega_1$, $\omega_2$, and $\omega_3$, which are captured by remote detectors. Analyzing the emitted light allows for non-invasive probing of the quantum correlations within the FQH ground state.}
    \label{fig:schematic}
\end{figure}

Figure~\ref{fig:schematic} shows the type of setup motivating this work. It consists of a layer hosting an FQH or FCI state. Adjacent to it, we place a sensing layer that hosts an ensemble of excitons pinned at positions $\mathbf{r}_i$, each with a characteristic emission frequency $\omega_{0,i}$. Even if the emitters are nominally identical, local strain fluctuations can shift their emission frequencies by different amounts, enabling independent spectral readout even when the emitters cannot be spatially resolved in diffraction-limited optical experiments.

Charge density near $\mathbf{r}_i$ shifts the emission frequency of the $i$th emitter by $\delta\omega_i=\omega_i-\omega_{0,i}$. This shift can be substantially larger for emitters with a permanent out-of-plane dipole moment, such as those hosted by twisted MoSe$_2$/WSe$_2$ bilayers or trilayers~\cite{Li2021,Lyu2026}, than for conventional quantum-dot-like emitters~\cite{Srivastava2015,He2015,Koperski2015,Chakraborty2015}. These dipolar emitters have been shown to detect individual electrons trapped a few tens of nanometres away in the out-of-plane direction~\cite{Li2021}. Importantly, given a finite distance $a$ between the FQH and sensing layers, the emitter senses the spatially averaged density over a range $\sim a$. This range could be adjusted by choosing the thickness of the hexagonal boron nitride (hBN) spacer. In particular, already a few-layer-thick hBN suffice to bring $a$ below the magnetic length $\ell_B$ for high magnetic fields of tens of tesla, whereas a spacerless geometry allows $a$ to be smaller than $\ell_B$ also for FCI phases hosted by twisted MoTe$_2$ bilayers~\cite{Cai2023signatures}. In this experimental setting, we can therefore probe charge-density correlations by measuring the time-delayed cross-correlation of the emission-frequency shifts of two emitters,
\begin{multline}
\langle\delta\omega_1(0) \delta\omega_2(t) \rangle \\ \propto \int_{\br_1'}\int_{\br_2'} V(\br_1-\br_1') V(\br_2- \br_2') \langle\rho(\br_1',0) \rho(\br_2',t) \rangle.
\end{multline}
$V(\mathbf{r})$ has a dipolar form and decays on $\sim{}a$ length scale. In the following, we will assume that $V(\mathbf{r})$ is sufficiently short-range (compared to $\ell_B$) that this can be neglected. We will loosen this restriction in Sec.~\ref{sec:broadening}. We will also focus on equal-time correlation functions. Then 
\begin{equation}
    \langle\delta\omega_1(0)\delta\omega_2(0)\rangle \propto \langle\rho(\br_1)\rho(\br_2)\rangle \propto g_2(\br_1,\br_2).
\end{equation}
Similarly 
\begin{multline}
    \langle\delta\omega_1(0)\delta\omega_2(0)\delta\omega_3(0)\rangle \\ \propto \langle\rho(\br_1)\rho(\br_2)\rho(\br_3)\rangle \propto g_3(\br_1,\br_2,\br_3).
\end{multline}
We neglect the interactions between the excitons.

\section{Methods}

\subsection{Model wavefunctions}

Many quantum Hall states are well described by model wavefunctions that are exact zero-energy states of specific short-range interaction Hamiltonians. These model wavefunctions have high overlaps with the ground states calculated from exact diagonalization with Coulomb interactions. In Appendix \ref{app:wavefunctions} we write down the expressions for all model wavefunctions used in the main text. However, while the model wavefunctions capture well the state at length scales larger than $\ell_B$, the Coulomb wavefunction deviates from the model wavefunction at length scales smaller than $\ell_B$. We will return to this point in Sec.~\ref{sec:Coulomb}.

\subsection{Correlation functions}

We evaluate the correlation functions on the Haldane sphere~\cite{Haldane1983} with $N$ particles at total flux $2Q=\nu^{-1}N-\mathcal S$, where $\nu$ and $\mathcal S$ are the filling factor and topological shift \cite{Wen1992shift}, respectively. The radius of the sphere is $R=\sqrt{Q}\,\ell_B$ with the magnetic length $\ell_B=\sqrt{\hbar/(eB)}$. A point is denoted by $\Omega=(\theta,\phi)$, with spinors $u=\cos(\theta/2)\,e^{i\phi/2}$ and $v=\sin(\theta/2)\,e^{-i\phi/2}$. The lowest Landau level (LLL) orbitals are $\phi_m(\Omega)=\mathcal N_m\,u^{Q+m}v^{Q-m}$, $m=-Q,\dots,Q$, with $|\mathcal N_m|^2=\frac{2Q+1}{4\pi}\binom{2Q}{Q-m}$. Two points separated by an angle $\gamma$ ($\cos\gamma=\hat{\bm n}_i\cdot\hat{\bm n}_j$) obey $|u_iv_j-u_jv_i|=\sin(\gamma/2)$ and have geodesic distance $r=R\gamma$. Planar model wavefunctions $\Psi(z_1,...,z_N)$ are carried over to the sphere by the stereographic projection via $z_i-z_j\to u_iv_j-u_jv_i$ to obtain $\Psi(\Omega_1,...,\Omega_N)$.
Model states are evaluated from their real-space expressions (Appendix~\ref{app:wavefunctions}), and Coulomb states from exact-diagonalization vectors. 
The $n$-particle density and its normalized form are
\begin{equation}
\rho_n(\Omega_1,\dots,\Omega_n)=\frac{N!}{(N-n)!}\,
\frac{\int_{k> n}\mathrm dA_k\,|\Psi|^2}{\int_k\mathrm dA_k\,|\Psi|^2},
\label{eq:rhon}
\end{equation}
\begin{equation}
g_n(\Omega_1,\dots,\Omega_n)=\frac{\rho_n(\Omega_1,\dots,\Omega_n)}{\bar\rho^{\,n}},
\label{eq:gn}
\end{equation}
with $\mathrm dA=R^2\mathrm d\Omega$ and $\bar\rho=N/4\pi R^2\xrightarrow{N\rightarrow\infty}\nu/2\pi\ell_B^2$. We consider isosceles triangles with legs $r$ and base $r'=qr$, with the electrons at
\begin{multline}
\Omega_1=(0,0),\quad\Omega_2=(r/R,0),\quad\Omega_3^\pm=(r/R,\pm\phi_q),\\ \qquad
\cos\phi_q=\frac{\cos(r'/R)-\cos^2(r/R)}{\sin^2(r/R)},
\label{eq:triangle}
\end{multline}
and $q=1$ is the equilateral triangle of side $r$. When three particles approach, the short-distance powers of $g_3$ and $g_2$ combine in the pair-normalized ratio~\cite{Zah2003}
\begin{equation}
R_3(r,q)=\frac{g_3(r,qr)}{g_2(r)^2\,g_2(qr)},
\label{eq:R3}
\end{equation}
and the short-distance power laws for $q=1$ are given by the local exponents
\begin{equation}
\alpha_2(r)\equiv\frac{\mathrm d\ln g_2}{\mathrm d\ln r}, \quad
\alpha_3(r)\equiv\frac{\mathrm d\ln g_3}{\mathrm d\ln r}
\label{eq:runningdef}
\end{equation}
and hence we introduce the ratio exponent
\begin{equation}
\beta_3(r)\equiv\frac{\mathrm d\ln R_3}{\mathrm d\ln r} =\alpha_3(r)-3\alpha_2(r).
\label{eq:beta3}
\end{equation}

\begin{figure}
    \centering
    \includegraphics[width=\linewidth]{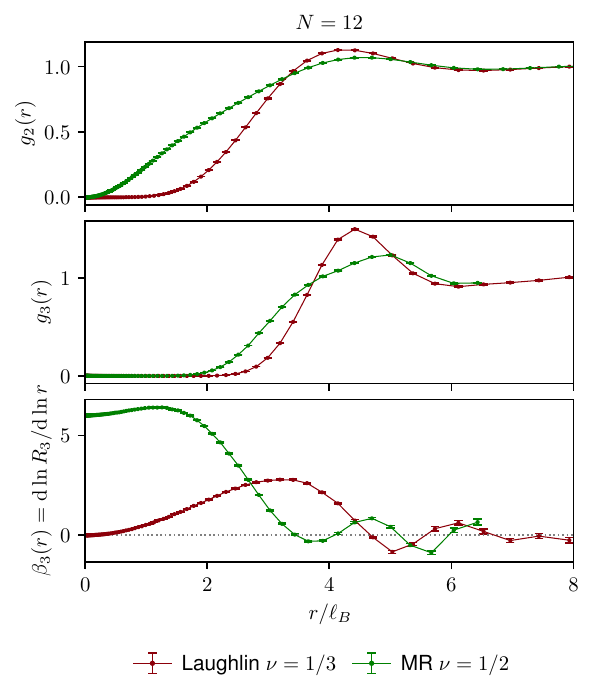}
    \caption{\textbf{Pair- and three-body correlations and the ratio exponent $\beta_3$ of the Laughlin and Moore--Read states, $N=12$}. Top and middle: $g_2(r)$ and equilateral $g_3(r)$, bottom: $\beta_3=d\ln R_3/d\ln r$. At short distances, $\beta_3$ approaches $0$ for Laughlin $\nu=1/3$ and $6$ for Moore--Read $\nu=1/2$.}
    \label{fig:g2g3beta3}
\end{figure}

Figure~\ref{fig:g2g3beta3} illustrates the motivation for introducing the pair-normalized ratio $R_3$.  Although both the Laughlin and Moore--Read states exhibit correlation holes in $g_2$ and $g_3$, their short-distance scaling is qualitatively different.  For the $\nu=1/3$ Laughlin state,
$
g_2(r)\sim r^6, g_3(r)\sim r^{18},
$
such that the three-particle suppression is completely accounted for by the three pairwise correlation holes: $R_3(r)\sim {\rm const.}$ and hence $\beta_3\to0$ as $r\to0$. In contrast, for the Moore--Read state on an equilateral triangle, $g_2(r)\sim r^2$. The two-particle vanishing property of the Moore--Read state thus has the smallest value of $\alpha_2=2$ permitted by the Pauli principle. On the other hand, $g_3(r)\sim r^{12}$, giving $R_3(r)\sim r^6$ and $\beta_3\to6$. Thus, $R_3$ removes the leading suppression already visible in the pair correlator and exposes additional short-distance structure that appears only when three particles are brought together, which is related to the three-body parent Hamiltonian of the Moore--Read state.

\subsection{Monte Carlo computation}
\label{sec:mc}
By rotational invariance we fix one electron at $\Omega_1$ to compute $g_2$, and two electrons at $\Omega_1$ and $\Omega_2$ to compute $g_3$ [Eq.~\eqref{eq:triangle}]. The remaining electrons are sampled using the Metropolis algorithm. Rather than histogramming particle separations, we use the normalized conditional areal density $p_i(\Omega)$ of each free electron. The Metropolis sampling, the construction and normalization of $p_i$, and the Fourier-transform procedure are described in Appendix~\ref{app:mc-details}.

The estimators for the correlation functions are
\begin{align}
g_2(r) &= \frac{1}{\bar\rho} \left\langle \sum_{i=2}^{N} \int_0^{2\pi}\frac{\mathrm d\phi}{2\pi}\, p_i(r/R,\phi) \right\rangle_1,
\label{eq:g2est}\\
g_3(r,q) &= \frac{g_2(r)}{2\bar\rho} \left\langle \sum_{\sigma=\pm}\sum_{i=3}^{N} p_i(\Omega_3^\sigma) \right\rangle_{2,r},
\label{eq:g3est}
\end{align}
where $\langle\cdots\rangle_1$ denotes the one-pinned ensemble and
$\langle\cdots\rangle_{2,r}$ denotes the two-pinned ensemble with the
second electron fixed at a distance $r$ from the first.

The exponents are evaluated using symmetric finite differences
\begin{align}
\alpha_2(r) & \simeq \frac{\ln[g_2((1+\epsilon)r)/g_2((1-\epsilon)r)]}{\ln[(1+\epsilon)/(1-\epsilon)]},
\label{eq:alpha2-fd}\\
\alpha_3(r,q) & \simeq \frac{\ln[g_3((1+\epsilon)r,q)/g_3((1-\epsilon)r,q)]}{\ln[(1+\epsilon)/(1-\epsilon)]}.
\label{eq:alpha3-fd}
\end{align}
The ratio exponent is $\beta_3(r,q)=\alpha_3(r,q)-2\alpha_2(r)-\alpha_2(qr)$, reducing to Eq.~\eqref{eq:beta3} for $q=1$.
Both finite differences are evaluated using the same samples as $g_2(r)$ and $g_3(r,q)$, so no additional Monte Carlo runs at shifted separations are required (Appendix~\ref{app:mc-details}). We take $\epsilon=0.02$ to balance the $O(\epsilon^2)$ finite-difference error and statistical variance.

\section{Results for model wavefunctions}

\subsection{Integer quantum Hall state}

As a warm-up, let us consider the integer quantum Hall case. For the Laughlin state with $\nu=1$, there is an analytical expression for the correlation functions. The two-particle correlation function for two particles a distance $r$ apart is
\begin{equation}
    g_2(r)=1-e^{-r^2/(2\ell_B^2)}.
    \label{eq:g2_IQH}
\end{equation}
In the $r\to0$ limit we have $g_2(r) \approx \frac{r^2}{2\ell_B^2} +...$ and hence $\alpha_2=2$. The three-particle correlation function for particles on an equilateral triangle with distance $r$ from each other is
\begin{equation}
g_3(r)
=
1
-3e^{-r^2/(2\ell_B^2)}
+
2e^{-3r^2/(4\ell_B^2)}
\cos\left(
\frac{\sqrt3\,r^2}{4\ell_B^2}
\right)
\label{eq:g3_IQH}
\end{equation}
and in the $r\to0$ limit $g_3(r) \approx \frac{r^6}{16\ell_B^6}+...$ such that $\alpha_3=6$ and therefore $\beta_3=\alpha_3-3\alpha_2=0$. This shows that the three-body correlations of the integer Laughlin state can all be explained by pairwise correlations of the particles as three of them are brought together, as expected. We will use the results for this $g_2$ later in Sec.~\ref{sec:broadening}.

\subsection{The $\nu=5/2$ candidates}

\begin{figure}
    \centering
    \includegraphics[width=\linewidth]{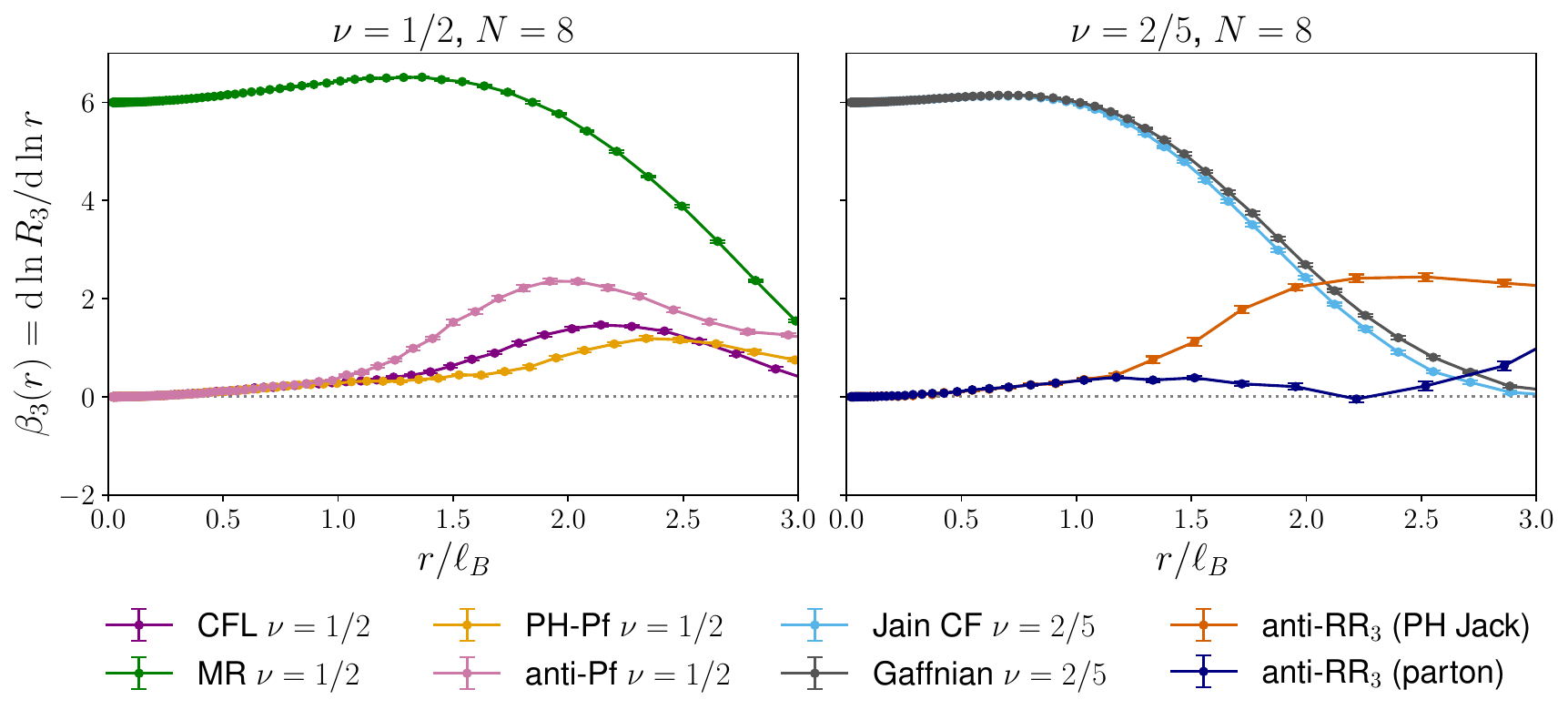}
    \caption{\textbf{Ratio exponent $\beta_3$ for the model states}, $N=8$. Left: at $\nu=1/2$, only the Moore--Read state approaches $\beta_3=6$ near $r\rightarrow 0$, while the other states approach $0$. Right: at $\nu=2/5$, the Jain CF and Gaffnian states approach $\beta_3=6$, whereas the anti--Read--Rezayi states approach $0$.}
    \label{fig:g2g3_nu12_nu25}
\end{figure}

In the half-filled second Landau level, there are three leading
candidates: the Pfaffian (Moore--Read) state~\cite{MOORE1991362}, its
particle--hole conjugate the anti-Pfaffian~\cite{Levin2007,Lee2007}, and the
particle--hole symmetric PH-Pfaffian~\cite{Son2015,Zucker2016} with three different shifts $\mathcal{S}=3, -1, 1$ respectively on the sphere. 

Numerical studies of the second Landau level that include Landau-level mixing mostly favor the anti-Pfaffian~\cite{RezayiSimon2011,Zaletel2015,Pakrouski2015,Rezayi2017}, thermal Hall conductance experiments~\cite{Banerjee2018,Dutta2022} point to the PH-Pfaffian, but they are not conclusive due to edge reconstruction~\cite{lotrič2025majoranaedgereconstructionnu52}. 

Figure~\ref{fig:g2g3_nu12_nu25} (left) compares the equilateral triangle ratio exponent $\beta_3$ for the corresponding trial states. Despite sharing the leading pair exponent $\alpha_2=2$ (Table~\ref{tab:exponents}), their short-distance triplet correlations differ. The Pfaffian approaches $\beta_3=6$, falling to $\beta_3=4$ for a generic triangle (see Appendix \ref{app:MRcluster}), consistent with its three-body clustering condition, whereas the anti-Pfaffian and PH-Pfaffian trial states approach zero.

The anti-Pfaffian clustering condition instead acts on holes and does not impose the corresponding exclusion on electron triplets. The electron-channel exponent therefore separates the Pfaffian from the other trial states, but does not distinguish the anti-Pfaffian from the PH-Pfaffian. Conversely, since the anti-Pfaffian is the particle--hole conjugate of the Pfaffian, its characteristic three-particle clustering is expected to appear in the hole coordinates. A complementary analysis of three-hole correlations may therefore distinguish the anti-Pfaffian from states that show no corresponding hole-sector clustering.

The composite Fermi liquid (CFL)~\cite{HLR1993,RezayiRead1994} is gapless and produces no plateau, so it is not a candidate for the $5/2$ state. We include it as the unpaired, nearly particle--hole-symmetric reference for completeness.

\subsection{The $\nu=2/5$ candidates}

The fractional quantum Hall state at $\nu=2/5$ provides a useful setting for comparing distinct microscopic mechanisms of three-particle clustering. We consider the Abelian Jain composite-fermion (CF) state, the Gaffnian, and two constructions of the particle--hole-conjugate $k=3$ Read--Rezayi (anti-RR$_3$) state~\cite{RR}.
The Jain state describes two filled CF $\Lambda$ levels~\cite{Jain1989composite}. Although it is not defined as the zero mode of a simple local few-body Hamiltonian, it possesses a nontrivial clustering and squeezing structure~\cite{RegnaultBernevigHaldane2009}. The Gaffnian, in contrast, is the exact zero-energy state of a three-body Hamiltonian~\cite{Simon2007Gaffnian}. Its nonunitary conformal-field-theory construction and divergent correlation length indicate a critical state rather than a stable incompressible phase~\cite{Read2009,Jolicoeur2014,Estienne2015}; here it serves as a clustering benchmark.

Despite these differences, the right panel of Fig.~\ref{fig:g2g3_nu12_nu25} shows that both the Jain CF and Gaffnian states approach $\beta_3=6$ for equilateral triangles, corresponding to $\alpha_3=12$ with the same leading pair exponent $\alpha_2=2$. Thus, pronounced three-particle suppression is not restricted to wavefunctions defined by an exact three-body clustering condition. The two states nevertheless exhibit different dependence on triangle geometry: for the isosceles configuration considered in Table~\ref{tab:exponents}, we obtain $\beta_3\simeq4$ for the Jain state, compared with $\beta_3=6$ for the Gaffnian. Their identical equilateral exponents therefore do not imply identical local clustering structures.

The anti-RR$_3$ state is of particular interest because it is a non-Abelian candidate~\cite{RezayiRead2009} for the $\nu=12/5$ plateau~\cite{Xia2004} in the second Landau level. Its quasiparticle spectrum contains Fibonacci anyons, which support universal topological quantum computation~\cite{Freedman2002,TQC}. Numerical studies using DMRG~\cite{Zhu2015,Mong2017} have provided evidence for Read--Rezayi order at $\nu=12/5$ and $13/5$, while exact-diagonalization studies~\cite{Pakrouski2016} have examined the competing effects of Landau-level mixing and finite quantum-well width. Here we compare the particle--hole-conjugated Read--Rezayi Jack state~\cite{Bernevig2008} with a parton construction~\cite{BalramBarkeshliRudner2019} at effective filling $\nu=2/5$.

Both anti-RR$_3$ constructions approach $\beta_3=0$ in Fig.~\ref{fig:g2g3_nu12_nu25}~(right panel), in contrast to the Jain CF and Gaffnian states. The additional short-distance triplet suppression found in the latter two states is therefore absent in the electron correlations of the anti-RR$_3$ trials. The comparison illustrates that three-particle clustering is sensitive to the microscopic organization of the wavefunction, rather than being determined solely by its filling factor or by whether it supports Abelian or non-Abelian excitations.

\begin{table}[t]
\centering

\caption{Short-distance exponents of the pair and three-particle correlation functions, from the fixed-coordinate Monte Carlo estimator at different $N$ considering rounded integer values.  The ``eq'' is the equilateral configuration $r_{12}=r_{13}=r_{23}$; the isosceles column has legs $r$ and base $qr$ at fixed $q\simeq1/2$.  The estimators are evaluated at prescribed points in continuous space, with no binning.}

\label{tab:exponents}

\setlength{\tabcolsep}{3.5pt}
\renewcommand{\arraystretch}{1.08}
\begin{tabular}{@{}lcccccc@{}}
\toprule
State & $\nu$ & Shift & $\alpha_2$ & $\alpha_3^{\rm eq}$ & $\beta_3^{\rm eq}$ & $\beta_3^{\,q\simeq0.5}$ \\
\midrule
Laughlin              & $1$   & 1 & $2$ & $6$  & $0$ & $0$ \\
Laughlin              & $1/3$ & 3 & $6$ & $18$ & $0$ & $0$ \\
\addlinespace
Pfaffian (Moore--Read) & $1/2$ & 3 & $2$ & $12$ & $6$ & $4$ \\
PH-Pfaffian           & $1/2$ & 1 & $2$ & $6$  & $0$ & $0$ \\
anti-Pfaffian         & $1/2$  & $-1$ & $2$ & $6$  & $0$ & $0$ \\
CF liquid             & $1/2$  & 2 & $2$ & $6$  & $0$ & $0$ \\
\addlinespace
Jain CF               & $2/5$ & 4 & $2$ & $12$ & $6$ & $4$ \\
Gaffnian              & $2/5$ & 4 & $2$ & $12$ & $6$ & $6$ \\
anti-RR$_3$ (Jack)    & $2/5$ & $-2$ & $2$ & $6$  & $0$ & $0$ \\
anti-RR$_3$ (parton)  & $2/5$ & $-2$ & $2$ & $6$  & $0$ & $0$ \\
\bottomrule
\end{tabular}
\end{table}

\begin{figure}
    \centering
    \includegraphics[width=\linewidth]{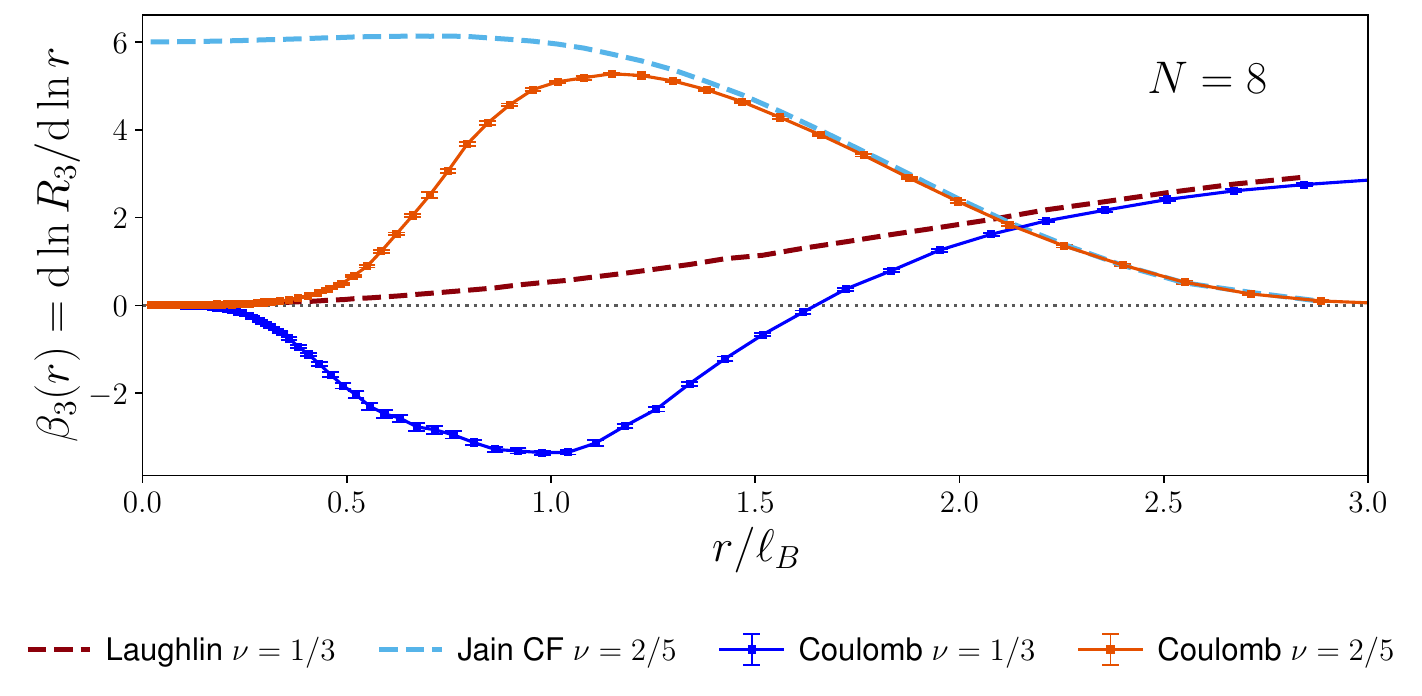}
    \caption{\textbf{Scale-dependent ratio exponent $\beta_3(r) =d\ln R_3/d\ln r$ for Coulomb and model states at $N=8$.} Solid curves are the exact Coulomb ground states and dashed curves the model wavefunctions at the same filling, both evaluated on equilateral triangles; the dotted line marks $\beta_3=0$. For Coulomb $\nu=1/3$, $\beta_3<0$ signals that the triplet correlation hole develops more slowly than the pair hole. In contrast, at $\nu=2/5$ the strong positive response reveals pronounced three-particle structure and approaches the Jain CF behavior around $r\sim\ell_B$. }
    \label{fig:beta3_nu12_nu25}
\end{figure}

\section{Challenges}
\subsection{Results for Coulomb wavefunctions}
\label{sec:Coulomb}

Model wavefunctions build their clustering into exact zeros; a Coulomb ground state must keep only the zero that Fermi statistics demands. We diagonalize the Coulomb interaction in the lowest Landau level (LLL)~\cite{Regnault2001DiagHam} at the Laughlin ($\nu=1/3$) and Jain ($\nu=2/5$) fillings and shifts, and compare the ground states with the model states in Fig.~\ref{fig:beta3_nu12_nu25}. The $\nu=2/5$ state is the Abelian Jain state of the lowest Landau level, not a candidate for $\nu=12/5$.

Both Coulomb states approach the generic Pauli limit $\beta_3=0$ as $r\rightarrow0$: Pauli exclusion gives $g_2\sim r^2$ and $g_3\sim r^6$, so $R_3=g_3/g_2^3$ tends to a constant. Thus, the model-state description captures the Coulomb correlations at $r\gtrsim\ell_B$, but not their asymptotic $r\rightarrow0$ behavior.

At $\nu=1/3$, the crossover has a direct interpretation in terms of the wavefunction zeros. With all other electron coordinates fixed, the Laughlin wavefunction has a third-order zero at the position of each electron. In the Coulomb ground state only the Pauli zero remains exactly pinned, while the two non-Pauli zeros are displaced over distances of order $\ell_B$ but remain correlated with the electron~\cite{wan2026zeroclusteringgeometryrealisticfractional}. Accordingly, the running pair exponent evolves from its Pauli value $\alpha_2=2$ at $r\ll\ell_B$ toward the Laughlin value $\alpha_2=6$ on the magnetic-length scale (see Fig.~\ref{fig:ed_alphabeta}). The triplet hole develops more slowly, such that $\alpha_3<3\alpha_2$ and $\beta_3$ acquires a pronounced negative minimum near $r\sim\ell_B$.

On the other hand, at $\nu=2/5$, $\beta_3$ develops a peak as $r$ increases. In the Jain state, the pairs obey the Pauli law $g_2\sim r^2$, and the pair correlations of the Coulomb and Jain states agree closely. But the three-particle correlations differ. Starting from zero, $\beta_3$ rises steeply on the magnetic length scale and follows the Jain curve for $r\gtrsim\,\ell_B$. 

The physically relevant information is therefore contained in the finite-scale evolution of $\beta_3(r)$ near $r\sim\ell_B$, rather than only in its universal $r\rightarrow0$ limit. At this intermediate scale the two Coulomb states respond oppositely, with pair-hole formation dominating at $\nu=1/3$ and an additional triplet suppression developing at $\nu=2/5$, before both approach their model states over a few magnetic lengths. The scale dependence of $\beta_3$ thus shows how the correlations of a realistic ground state evolve toward those of its model wavefunction.

\subsection{Broadening due to finite-range interactions}
\label{sec:broadening}

\begin{figure}[h]
    \centering
    \includegraphics[width=\linewidth]{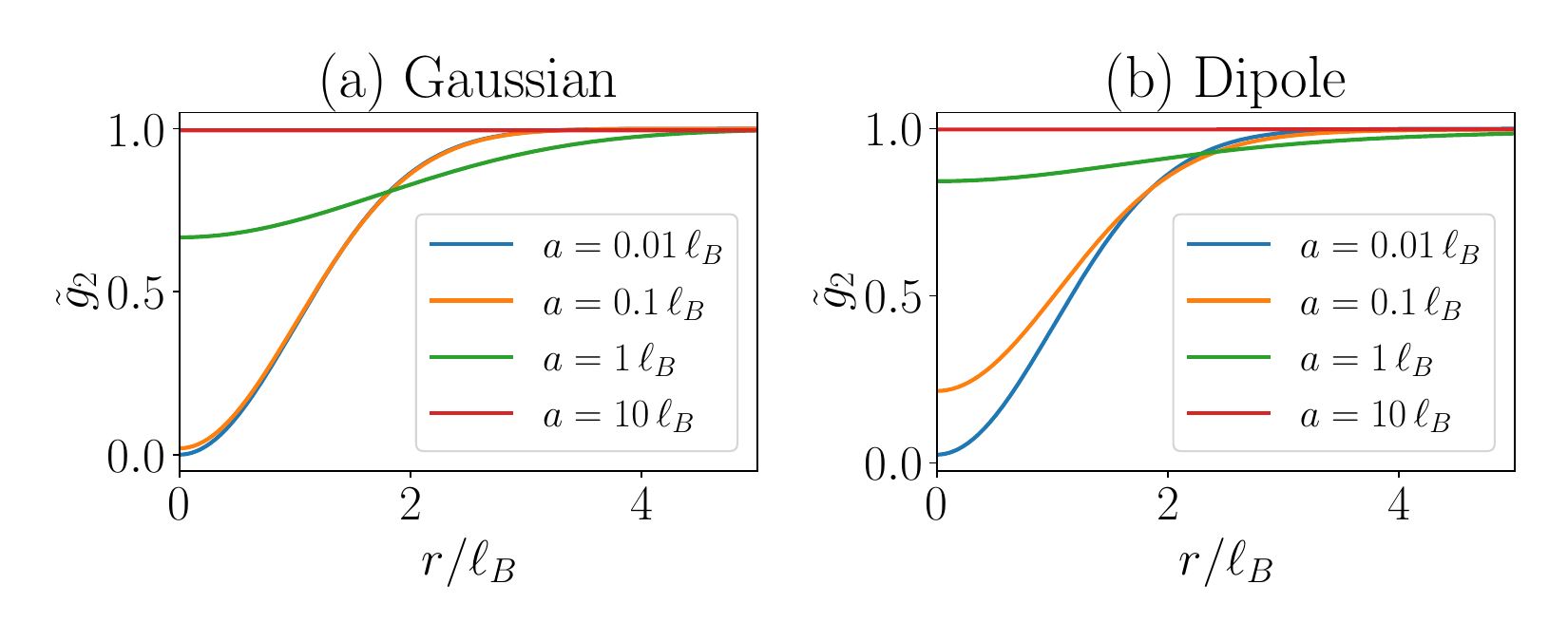}
    \caption{\textbf{Effect of broadening for $\nu=1$.} For the integer quantum Hall state at $\nu=1$, we consider the effect of the finite range of the exciton-electron interaction. We use two models: (a) a Gaussian potential $V(r)\propto e^{-r^2/a^2}$ and (b) a dipole at distance $a$ from the plane $V(r)\propto (r^2+a^2)^{-3/2}$.}
    \label{fig:G_spreading}
\end{figure}

Experimentally, we expect the sensors to be influenced by long-range electrostatic interactions. The charge sensors are not only probing the charge exactly below the sensor but instead probe the charge smeared over a finite disk. The effect of this will be a broadening of the experimentally measured correlation functions. To investigate the effect of this broadening, we consider the sensor interacting with the electrons in the two-dimensional electron gas via an interaction $V(r)$. The effectively measured two-particle correlation function which we denote $\tilde g_2(r)$ will be
\begin{multline}
\tilde g_2(|\mathbf{r}_1-\mathbf{r}_2|)  \propto \int_{\mathbf{r}_1',\mathbf{r}_2'} V(\mathbf{r}_1-\mathbf{r}_1')V(\mathbf{r}_2-\mathbf{r}_2') g_2(|\mathbf{r}_1'-\mathbf{r}_2'|)
\end{multline}
and similarly for $\tilde g_3(r)$. We will assume two different forms of $V(r)$, a Gaussian potential $V(r)\propto e^{-r^2/a^2}$ and a dipole potential $V(r)\propto (r^2+a^2)^{-3/2}$. 

For simplicity, we work with the integer quantum Hall case $\nu=1$, where we have analytical expression for $g_2(r)$ and $g_3(r)$ in Eqs.~\eqref{eq:g2_IQH} and \eqref{eq:g3_IQH}, respectively. As can be seen in Fig.~\ref{fig:G_spreading}, the correlation hole gets washed out once $a\sim \ell_B$. This emphasizes the importance of screening the long-range sensor-electron interaction as much as possible in order to be able to extract information from $\tilde g_2$ and $\tilde g_3$. One possibility is to use gate screening, where nearby metallic gates screen the long-range Coulomb interaction.

\section{Conclusion}

We have proposed and theoretically characterized a scheme for probing the intrinsic multi-particle correlations of FQH states using spatially separated excitonic sensors. By measuring correlated frequency shifts at three distinct sensor positions, this scheme gives direct, non-invasive optical access to the two- and three-body density correlators $g_2$ and $g_3$, and in particular to the pair-normalized ratio $R_3=g_3/(g_2)^3$, whose short-distance scaling isolates genuine three-body correlations beyond what is already encoded in the pairwise correlator $g_2$.
 
Applying this diagnostic to a representative set of model wavefunctions, we find that it sharply discriminates between competing candidate states at filling factors where the nature of the ground state remains experimentally contested. At $\nu=1/2$, the Moore--Read (Pfaffian) state displays a pronounced enhancement of the three-body exponent at short distances --- a direct fingerprint of its defining three-body clustering property --- while its particle-hole conjugate (anti-Pfaffian) and the particle-hole-symmetric Pfaffian show no such enhancement despite being difficult to distinguish by several existing probes. At $\nu=2/5$, we find that both the Jain composite-fermion state and the Gaffnian state exhibit a comparably strong three-body signal, whereas the anti-Read--Rezayi constructions do not --- demonstrating that this diagnostic extends beyond simple paired states to the richer clustering structure of hierarchy and parton constructions. These results suggest that three-body correlation measurements offer a qualitatively new, local, and conceptually simple route to resolving long-standing ambiguities in the identification of non-Abelian quantum Hall states, complementary to thermal Hall conductance and interferometric probes.
 
We have also examined two effects that will shape the interpretation of any experimental realization of this proposal. First, replacing model wavefunctions with realistic Coulomb ground states reveals scale-dependent behavior absent from the model states: because Pauli exclusion pins only one of the three short-distance zeros expected in, e.g., the Laughlin wavefunction, the ratio exponent for the Coulomb $\nu=1/3$ state can even change sign at short distance, while the Coulomb $\nu=2/5$ state is found to approach the Jain composite-fermion prediction only once $r \gtrsim \ell_B$. Rather than being purely a complication, this scale dependence is itself diagnostic, as it probes directly how closely the physical ground state tracks its idealized model wavefunction as a function of length scale. Furthermore, the irrelevant regime $r\ll \ell_B$ is anyway hardly accessible by experiments due to limitations in determining the emitter locations. Second, because a physical exciton probes a spatially averaged rather than point-like density, we considered the effect of finite sensor extent using both Gaussian and dipolar interactions between the excitons and the electrons; the characteristic short-distance signatures persist provided the sensor--FQH layer separation and exciton extent remain small compared to $\ell_B$, which can be experimentally realized for thin hBN spacers.
 
Taken together, our results indicate that exciton-based multi-point sensing is a promising and experimentally accessible tool for distinguishing candidate non-Abelian phases, most urgently the three leading $\nu=5/2$ candidates. Realizing this proposal will require close integration of a sensing layer with the quantum Hall system; promising routes include van der Waals heterostructures with thin hBN spacers or even a spacerless geometry, which offer the proximity and fabrication precision needed to keep the relevant length scales below $\ell_B$. More broadly, because the method relies only on local bulk density fluctuations rather than, e.g., thermal edge transport, it should extend naturally to fractional Chern insulators in moir\'e materials, where optical and excitonic probes are already native experimental tools. Future work should incorporate the full dipolar and time-resolved structure of the exciton-density coupling, extend the analysis to finite temperature, and develop a quantitative experimental protocol for extracting the exponents $\alpha_2$, $\alpha_3$ (or their combination) from measured correlation data.

The method can be extended further by studying higher-order correlation functions. For example, the correlator $g_4(r)$ would be relevant for wavefunctions with clustering of four particles such as the $k=3$ Read–Rezayi state. Another extension would be to consider correlations in time rather than spatial correlations, as recently explored in a Chern ferromagnet~\cite{Ma2026}. 
\\
\\
\textbf{Acknowledgements.---} Exact diagonalization calculations were performed using DiagHam \cite{Regnault2001DiagHam}. G.W.~is supported by the Swiss National Science Foundation (SNSF) via Ambizione grant number PZ00P2-216183. T.N. and S.D. acknowledge support from the Swiss National Science Foundation through a Consolidator Grant (iTQC, TMCG-2\_213805) and a Quantum grant (20QU-1\_225225). A.~S. acknowledges funding from the State Secretariat for Education, Research and Innovation (SERI)-funded European Research Council Consolidator Grant TuneInt2Quantum (No.~101043957) and the Swiss National Science Foundation grant 200021-236651. A part of this work was funded with a grant from the Foundation for the University of Geneva. T.S. was supported by the European Commission through the ERC grant
OptoQuantTOP (Grant Number 101219354). The
views and opinions expressed are those of the authors only and do not
necessarily reflect those of the European Union. Neither the European Union
nor the granting authorities can be held responsible for them.

\bibliography{bib}

@article{Laughlin1983,
  title = {Anomalous Quantum Hall Effect: An Incompressible Quantum Fluid with Fractionally Charged Excitations},
  author = {Laughlin, R. B.},
  journal = {Phys. Rev. Lett.},
  volume = {50},
  issue = {18},
  pages = {1395--1398},
  numpages = {0},
  year = {1983},
  month = {May},
  publisher = {American Physical Society},
  doi = {10.1103/PhysRevLett.50.1395},
  url = {https://link.aps.org/doi/10.1103/PhysRevLett.50.1395}
}

@article{Neupert2011,
  title = {Fractional Quantum Hall States at Zero Magnetic Field},
  author = {Neupert, Titus and Santos, Luiz and Chamon, Claudio and Mudry, Christopher},
  journal = {Phys. Rev. Lett.},
  volume = {106},
  issue = {23},
  pages = {236804},
  numpages = {4},
  year = {2011},
  month = {Jun},
  publisher = {American Physical Society},
  doi = {10.1103/PhysRevLett.106.236804},
  url = {https://link.aps.org/doi/10.1103/PhysRevLett.106.236804}
}

@article{DEPICCIOTTO1998395,
	author = {R de-Picciotto and M Reznikov and M Heiblum and V Umansky and G Bunin and D Mahalu},
	doi = {https://doi.org/10.1016/S0921-4526(98)00139-2},
	issn = {0921-4526},
	journal = {Physica B: Condensed Matter},
	pages = {395-400},
	title = {Direct observation of a fractional charge},
	url = {https://www.sciencedirect.com/science/article/pii/S0921452698001392},
	volume = {249-251},
	year = {1998}}

@article{Saminadayar,
  title = {Observation of the $\mathit{e}\mathit{/}3$ Fractionally Charged Laughlin Quasiparticle},
  author = {Saminadayar, L. and Glattli, D. C. and Jin, Y. and Etienne, B.},
  journal = {Phys. Rev. Lett.},
  volume = {79},
  issue = {13},
  pages = {2526--2529},
  numpages = {0},
  year = {1997},
  month = {Sep},
  publisher = {American Physical Society},
  doi = {10.1103/PhysRevLett.79.2526},
  url = {https://link.aps.org/doi/10.1103/PhysRevLett.79.2526}
}

@article{MOORE1991362,
	author = {Gregory Moore and Nicholas Read},
	doi = {https://doi.org/10.1016/0550-3213(91)90407-O},
	issn = {0550-3213},
	journal = {Nuclear Physics B},
	number = {2},
	pages = {362-396},
	title = {Nonabelions in the fractional quantum hall effect},
	url = {https://www.sciencedirect.com/science/article/pii/055032139190407O},
	volume = {360},
	year = {1991}}

@article{Sheng2011,
	author = {Sheng, D. N. and Gu, Zheng-Cheng and Sun, Kai and Sheng, L.},
	date = {2011/07/12},
	doi = {10.1038/ncomms1380},
	id = {Sheng2011},
	isbn = {2041-1723},
	journal = {Nature Communications},
	number = {1},
	pages = {389},
	title = {Fractional quantum Hall effect in the absence of Landau levels},
	url = {https://doi.org/10.1038/ncomms1380},
	volume = {2},
	year = {2011}}

@article{Regnault2011,
  title = {Fractional Chern Insulator},
  author = {Regnault, N. and Bernevig, B. Andrei},
  journal = {Phys. Rev. X},
  volume = {1},
  issue = {2},
  pages = {021014},
  numpages = {14},
  year = {2011},
  month = {Dec},
  publisher = {American Physical Society},
  doi = {10.1103/PhysRevX.1.021014},
  url = {https://link.aps.org/doi/10.1103/PhysRevX.1.021014}
}

@article{Bernevig2008,
  title = {Model Fractional Quantum Hall States and Jack Polynomials},
  author = {Bernevig, B. Andrei and Haldane, F. D. M.},
  journal = {Phys. Rev. Lett.},
  volume = {100},
  issue = {24},
  pages = {246802},
  numpages = {4},
  year = {2008},
  month = {Jun},
  publisher = {American Physical Society},
  doi = {10.1103/PhysRevLett.100.246802},
  url = {https://link.aps.org/doi/10.1103/PhysRevLett.100.246802}
}

@article{Wojs2005,
  title = {Three-body correlations and finite-size effects in Moore-Read states on a sphere},
  author = {W\'ojs, Arkadiusz and Quinn, John J.},
  journal = {Phys. Rev. B},
  volume = {71},
  issue = {4},
  pages = {045324},
  numpages = {12},
  year = {2005},
  month = {Jan},
  publisher = {American Physical Society},
  doi = {10.1103/PhysRevB.71.045324},
  url = {https://link.aps.org/doi/10.1103/PhysRevB.71.045324}
}

@article{TQC,
  title = {Non-Abelian anyons and topological quantum computation},
  author = {Nayak, Chetan and Simon, Steven H. and Stern, Ady and Freedman, Michael and Das Sarma, Sankar},
  journal = {Rev. Mod. Phys.},
  volume = {80},
  issue = {3},
  pages = {1083--1159},
  numpages = {0},
  year = {2008},
  month = {Sep},
  publisher = {American Physical Society},
  doi = {10.1103/RevModPhys.80.1083},
  url = {https://link.aps.org/doi/10.1103/RevModPhys.80.1083}
}

@article{JK,
author = {Jain, J. K. and Kamilla, R. K.},
title = {Composite Fermions in the Hilbert Space of the Lowest Electronic Landau Level},
journal = {International Journal of Modern Physics B},
volume = {11},
number = {22},
pages = {2621-2660},
year = {1997},
doi = {10.1142/S0217979297001301}
}

@misc{Regnault2001DiagHam,

  author       = {N. Regnault},

  title        = {{DiagHam}},

  year         = {2001},

  howpublished = {\url{http://www.nick-ux.org/diagham}},

  note         = {Code repository}

}

@article{Wen1992shift,
  title = {Shift and spin vector: New topological quantum numbers for the Hall fluids},
  author = {Wen, X. G. and Zee, A.},
  journal = {Phys. Rev. Lett.},
  volume = {69},
  issue = {6},
  pages = {953--956},
  numpages = {0},
  year = {1992},
  month = {Aug},
  publisher = {American Physical Society},
  doi = {10.1103/PhysRevLett.69.953},
  url = {https://link.aps.org/doi/10.1103/PhysRevLett.69.953}
}

@article{Cai2023signatures,
	author = {Cai, Jiaqi and Anderson, Eric and Wang, Chong and Zhang, Xiaowei and Liu, Xiaoyu and Holtzmann, William and Zhang, Yinong and Fan, Fengren and Taniguchi, Takashi and Watanabe, Kenji and Ran, Ying and Cao, Ting and Fu, Liang and Xiao, Di and Yao, Wang and Xu, Xiaodong},
	date = {2023/10/01},
	doi = {10.1038/s41586-023-06289-w},
	id = {Cai2023},
	isbn = {1476-4687},
	journal = {Nature},
	number = {7981},
	pages = {63--68},
	title = {Signatures of fractional quantum anomalous Hall states in twisted {MoTe$_2$}},
	url = {https://doi.org/10.1038/s41586-023-06289-w},
	volume = {622},
	year = {2023}}

@article{Wang2025Hidden,
	author = {Wang, Yiping and Choe, Jeongheon and Anderson, Eric and Li, Weijie and Ingham, Julian and Arsenault, Eric A. and Li, Yiliu and Hu, Xiaodong and Taniguchi, Takashi and Watanabe, Kenji and Roy, Xavier and Basov, Dmitri and Xiao, Di and Queiroz, Raquel and Hone, James C. and Xu, Xiaodong and Zhu, X. -Y.},
	date = {2025/05/01},
	doi = {10.1038/s41586-025-08954-8},
	id = {Wang2025},
	isbn = {1476-4687},
	journal = {Nature},
	number = {8065},
	pages = {1149--1155},
	title = {Hidden states and dynamics of fractional fillings in twisted MoTe$_2$ bilayers},
	url = {https://doi.org/10.1038/s41586-025-08954-8},
	volume = {641},
	year = {2025}}

@article{Zeng2023thermodynamic,
	author = {Zeng, Yihang and Xia, Zhengchao and Kang, Kaifei and Zhu, Jiacheng and Kn{\"u}ppel, Patrick and Vaswani, Chirag and Watanabe, Kenji and Taniguchi, Takashi and Mak, Kin Fai and Shan, Jie},
	date = {2023/10/01},
	doi = {10.1038/s41586-023-06452-3},
	id = {Zeng2023},
	isbn = {1476-4687},
	journal = {Nature},
	number = {7981},
	pages = {69--73},
	title = {Thermodynamic evidence of fractional Chern insulator in moir{\'e} MoTe$_2$},
	url = {https://doi.org/10.1038/s41586-023-06452-3},
	volume = {622},
	year = {2023}}

@article{Xu2023observation,
  title = {Observation of Integer and Fractional Quantum Anomalous Hall Effects in Twisted Bilayer ${\mathrm{MoTe}}_{2}$},
  author = {Xu, Fan and Sun, Zheng and Jia, Tongtong and Liu, Chang and Xu, Cheng and Li, Chushan and Gu, Yu and Watanabe, Kenji and Taniguchi, Takashi and Tong, Bingbing and Jia, Jinfeng and Shi, Zhiwen and Jiang, Shengwei and Zhang, Yang and Liu, Xiaoxue and Li, Tingxin},
  journal = {Phys. Rev. X},
  volume = {13},
  issue = {3},
  pages = {031037},
  numpages = {12},
  year = {2023},
  month = {Sep},
  publisher = {American Physical Society},
  doi = {10.1103/PhysRevX.13.031037},
  url = {https://link.aps.org/doi/10.1103/PhysRevX.13.031037}
}

@article{Park2025Ferromagnetism,
	author = {Park, Heonjoon and Cai, Jiaqi and Anderson, Eric and Zhang, Xiao-Wei and Liu, Xiaoyu and Holtzmann, William and Li, Weijie and Wang, Chong and Hu, Chaowei and Zhao, Yuzhou and Taniguchi, Takashi and Watanabe, Kenji and Yang, Jihui and Cobden, David and Chu, Jiun-haw and Regnault, Nicolas and Bernevig, B. Andrei and Fu, Liang and Cao, Ting and Xiao, Di and Xu, Xiaodong},
	date = {2025/04/01},
	doi = {10.1038/s41567-025-02804-0},
	id = {Park2025},
	isbn = {1745-2481},
	journal = {Nature Physics},
	number = {4},
	pages = {549--555},
	title = {Ferromagnetism and topology of the higher flat band in a fractional Chern insulator},
	url = {https://doi.org/10.1038/s41567-025-02804-0},
	volume = {21},
	year = {2025}}

@article{Ji2024Local,
	author = {Ji, Zhurun and Park, Heonjoon and Barber, Mark E. and Hu, Chaowei and Watanabe, Kenji and Taniguchi, Takashi and Chu, Jiun-Haw and Xu, Xiaodong and Shen, Zhi-Xun},
	date = {2024/11/01},
	doi = {10.1038/s41586-024-08092-7},
	id = {Ji2024},
	isbn = {1476-4687},
	journal = {Nature},
	number = {8039},
	pages = {578--583},
	title = {Local probe of bulk and edge states in a fractional Chern insulator},
	url = {https://doi.org/10.1038/s41586-024-08092-7},
	volume = {635},
	year = {2024}}

@misc{redekop2024directmagneticimagingfractional,
      title={Direct magnetic imaging of fractional Chern insulators in twisted MoTe$_2$ with a superconducting sensor}, 
      author={Evgeny Redekop and Canxun Zhang and Heonjoon Park and Jiaqi Cai and Eric Anderson and Owen Sheekey and Trevor Arp and Grigory Babikyan and Samuel Salters and Kenji Watanabe and Takashi Taniguchi and Xiaodong Xu and Andrea F. Young},
      year={2024},
      eprint={2405.10269},
      archivePrefix={arXiv},
}

@article{Anderson2024Trion,
	author = {Anderson, Eric and Cai, Jiaqi and Reddy, Aidan P. and Park, Heonjoon and Holtzmann, William and Davis, Kai and Taniguchi, Takashi and Watanabe, Kenji and Smolenski, Tomasz and Imamo{\u g}lu, Ata{\c c} and Cao, Ting and Xiao, Di and Fu, Liang and Yao, Wang and Xu, Xiaodong},
	date = {2024/11/01},
	doi = {10.1038/s41586-024-08134-0},
	id = {Anderson2024},
	isbn = {1476-4687},
	journal = {Nature},
	number = {8039},
	pages = {590--595},
	title = {Trion sensing of a zero-field composite Fermi liquid},
	url = {https://doi.org/10.1038/s41586-024-08134-0},
	volume = {635},
	year = {2024}}

@article{Haldane1983,
  title = {Fractional Quantization of the Hall Effect: A Hierarchy of Incompressible Quantum Fluid States},
  author = {Haldane, F. D. M.},
  journal = {Phys. Rev. Lett.},
  volume = {51},
  issue = {7},
  pages = {605--608},
  numpages = {0},
  year = {1983},
  month = {Aug},
  publisher = {American Physical Society},
  doi = {10.1103/PhysRevLett.51.605},
  url = {https://link.aps.org/doi/10.1103/PhysRevLett.51.605}
}

@article{RR,
  title = {Beyond paired quantum Hall states: Parafermions and incompressible states in the first excited Landau level},
  author = {Read, N. and Rezayi, E.},
  journal = {Phys. Rev. B},
  volume = {59},
  issue = {12},
  pages = {8084--8092},
  numpages = {0},
  year = {1999},
  month = {Mar},
  publisher = {American Physical Society},
  doi = {10.1103/PhysRevB.59.8084},
  url = {https://link.aps.org/doi/10.1103/PhysRevB.59.8084}
}

@article{Zah2003,
  title = {Three-Particle Correlations in Simple Liquids},
  author = {Zahn, K. and Maret, G. and Ru{\ss{}}, C. and von Gr{\"u}nberg, H. H.},
  journal = {Phys. Rev. Lett.},
  volume = {91},
  issue = {11},
  pages = {115502},
  numpages = {4},
  year = {2003},
  month = {Sep},
  publisher = {American Physical Society},
  doi = {10.1103/PhysRevLett.91.115502},
  url = {https://link.aps.org/doi/10.1103/PhysRevLett.91.115502}
}

@misc{wan2026zeroclusteringgeometryrealisticfractional,
      title={Zero-Clustering Geometry in Realistic Fractional Quantum Hall Wave Functions}, 
      author={Xin Wan and Ziang Wang and Zi-Xiang Hu and Zhao Liu},
      year={2026},
      eprint={2608.04395},
      archivePrefix={arXiv},
}

@article{Jain1989composite,
  title = {Composite-fermion approach for the fractional quantum Hall effect},
  author = {Jain, J. K.},
  journal = {Phys. Rev. Lett.},
  volume = {63},
  issue = {2},
  pages = {199--202},
  numpages = {0},
  year = {1989},
  month = {Jul},
  publisher = {American Physical Society},
  doi = {10.1103/PhysRevLett.63.199},
  url = {https://link.aps.org/doi/10.1103/PhysRevLett.63.199}
}

@article{Popert2022,
  author  = {Popert, A. and Shimazaki, Y. and Kroner, M. and Watanabe, K. and Taniguchi, T. and Imamo{\u{g}}lu, A. and Smole{\'n}ski, T.},
  title   = {Optical Sensing of Fractional Quantum {H}all Effect in Graphene},
  journal = {Nano Letters},
  volume  = {22},
  number  = {18},
  pages   = {7363--7369},
  year    = {2022},
  doi     = {10.1021/acs.nanolett.2c02000},
}

@article{Levin2007,
  title = {Particle-Hole Symmetry and the Pfaffian State},
  author = {Levin, Michael and Halperin, Bertrand I. and Rosenow, Bernd},
  journal = {Phys. Rev. Lett.},
  volume = {99},
  issue = {23},
  pages = {236806},
  numpages = {4},
  year = {2007},
  month = {Dec},
  publisher = {American Physical Society},
  doi = {10.1103/PhysRevLett.99.236806},
  url = {https://link.aps.org/doi/10.1103/PhysRevLett.99.236806}
}

@article{Lee2007,
  title = {Particle-Hole Symmetry and the $\ensuremath{\nu}=\frac{5}{2}$ Quantum Hall State},
  author = {Lee, Sung-Sik and Ryu, Shinsei and Nayak, Chetan and Fisher, Matthew P. A.},
  journal = {Phys. Rev. Lett.},
  volume = {99},
  issue = {23},
  pages = {236807},
  numpages = {4},
  year = {2007},
  month = {Dec},
  publisher = {American Physical Society},
  doi = {10.1103/PhysRevLett.99.236807},
  url = {https://link.aps.org/doi/10.1103/PhysRevLett.99.236807}
}

@article{Son2015,
  title = {Is the Composite Fermion a Dirac Particle?},
  author = {Son, Dam Thanh},
  journal = {Phys. Rev. X},
  volume = {5},
  issue = {3},
  pages = {031027},
  numpages = {14},
  year = {2015},
  month = {Sep},
  publisher = {American Physical Society},
  doi = {10.1103/PhysRevX.5.031027},
  url = {https://link.aps.org/doi/10.1103/PhysRevX.5.031027}
}

@article{Zucker2016,
  title = {Stabilization of the Particle-Hole Pfaffian Order by Landau-Level Mixing and Impurities That Break Particle-Hole Symmetry},
  author = {Zucker, P. T. and Feldman, D. E.},
  journal = {Phys. Rev. Lett.},
  volume = {117},
  issue = {9},
  pages = {096802},
  numpages = {5},
  year = {2016},
  month = {Aug},
  publisher = {American Physical Society},
  doi = {10.1103/PhysRevLett.117.096802},
  url = {https://link.aps.org/doi/10.1103/PhysRevLett.117.096802}
}

@article{HLR1993,
  title = {Theory of the half-filled Landau level},
  author = {Halperin, B. I. and Lee, Patrick A. and Read, Nicholas},
  journal = {Phys. Rev. B},
  volume = {47},
  issue = {12},
  pages = {7312--7343},
  numpages = {0},
  year = {1993},
  month = {Mar},
  publisher = {American Physical Society},
  doi = {10.1103/PhysRevB.47.7312},
  url = {https://link.aps.org/doi/10.1103/PhysRevB.47.7312}
}

@article{RezayiRead1994,
  title = {Fermi-liquid-like state in a half-filled Landau level},
  author = {Rezayi, E. and Read, N.},
  journal = {Phys. Rev. Lett.},
  volume = {72},
  issue = {6},
  pages = {900--903},
  numpages = {0},
  year = {1994},
  month = {Feb},
  publisher = {American Physical Society},
  doi = {10.1103/PhysRevLett.72.900},
  url = {https://link.aps.org/doi/10.1103/PhysRevLett.72.900}
}

@article{RezayiSimon2011,
  title = {Breaking of Particle-Hole Symmetry by Landau Level Mixing in the $\ensuremath{\nu}=5/2$ Quantized Hall State},
  author = {Rezayi, Edward H. and Simon, Steven H.},
  journal = {Phys. Rev. Lett.},
  volume = {106},
  issue = {11},
  pages = {116801},
  numpages = {4},
  year = {2011},
  month = {Mar},
  publisher = {American Physical Society},
  doi = {10.1103/PhysRevLett.106.116801},
  url = {https://link.aps.org/doi/10.1103/PhysRevLett.106.116801}
}

@misc{lotrič2025majoranaedgereconstructionnu52,
      title={Majorana edge reconstruction and the $\nu=5/2$ non-Abelian thermal Hall puzzle}, 
      author={Tevž Lotrič and Taige Wang and Michael P. Zaletel and Steven H. Simon and S. A. Parameswaran},
      year={2025},
      eprint={2507.07161},
      archivePrefix={arXiv},
}

@article{Zaletel2015,
  title = {Infinite density matrix renormalization group for multicomponent quantum Hall systems},
  author = {Zaletel, Michael P. and Mong, Roger S. K. and Pollmann, Frank and Rezayi, Edward H.},
  journal = {Phys. Rev. B},
  volume = {91},
  issue = {4},
  pages = {045115},
  numpages = {12},
  year = {2015},
  month = {Jan},
  publisher = {American Physical Society},
  doi = {10.1103/PhysRevB.91.045115},
  url = {https://link.aps.org/doi/10.1103/PhysRevB.91.045115}
}

@article{Pakrouski2015,
  title = {Phase Diagram of the $\ensuremath{\nu}=5/2$ Fractional Quantum Hall Effect: Effects of Landau-Level Mixing and Nonzero Width},
  author = {Pakrouski, Kiryl and Peterson, Michael R. and Jolicoeur, Thierry and Scarola, Vito W. and Nayak, Chetan and Troyer, Matthias},
  journal = {Phys. Rev. X},
  volume = {5},
  issue = {2},
  pages = {021004},
  numpages = {18},
  year = {2015},
  month = {Apr},
  publisher = {American Physical Society},
  doi = {10.1103/PhysRevX.5.021004},
  url = {https://link.aps.org/doi/10.1103/PhysRevX.5.021004}
}

@article{Rezayi2017,
  title = {Landau Level Mixing and the Ground State of the $\ensuremath{\nu}=5/2$ Quantum Hall Effect},
  author = {Rezayi, Edward H.},
  journal = {Phys. Rev. Lett.},
  volume = {119},
  issue = {2},
  pages = {026801},
  numpages = {5},
  year = {2017},
  month = {Jul},
  publisher = {American Physical Society},
  doi = {10.1103/PhysRevLett.119.026801},
  url = {https://link.aps.org/doi/10.1103/PhysRevLett.119.026801}
}

@article{Banerjee2018,
  author = {M. Banerjee and M. Heiblum and V. Umansky and D. E. Feldman and Y. Oreg and A. Stern},
  title = {Observation of half-integer thermal Hall conductance},
  journal = {Nature},
  volume = {559},
  pages = {205},
  year = {2018},
  doi = {10.1038/s41586-018-0184-1}
}

@article{Dutta2022,
  author  = {B. Dutta and V. Umansky and M. Banerjee and M. Heiblum},
  title   = {Isolated ballistic non-abelian interface channel},
  journal = {Science},
  volume  = {377},
  number  = {6611},
  pages   = {1198},
  year    = {2022},
  doi     = {10.1126/science.abm6571},
  url     = {https://doi.org/10.1126/science.abm6571}
}

@article{Pakrouski2016,
  title = {Enigmatic 12/5 fractional quantum Hall effect},
  author = {Pakrouski, Kiryl and Troyer, Matthias and Wu, Yang-Le and Das Sarma, Sankar and Peterson, Michael R.},
  journal = {Phys. Rev. B},
  volume = {94},
  issue = {7},
  pages = {075108},
  numpages = {7},
  year = {2016},
  month = {Aug},
  publisher = {American Physical Society},
  doi = {10.1103/PhysRevB.94.075108},
  url = {https://link.aps.org/doi/10.1103/PhysRevB.94.075108}
}

@article{Zhu2015,
  title = {Fractional Quantum Hall States at $\ensuremath{\nu}=13/5$ and $12/5$ and Their Non-Abelian Nature},
  author = {Zhu, W. and Gong, S. S. and Haldane, F. D. M. and Sheng, D. N.},
  journal = {Phys. Rev. Lett.},
  volume = {115},
  issue = {12},
  pages = {126805},
  numpages = {6},
  year = {2015},
  month = {Sep},
  publisher = {American Physical Society},
  doi = {10.1103/PhysRevLett.115.126805},
  url = {https://link.aps.org/doi/10.1103/PhysRevLett.115.126805}
}

@article{Simon2007Gaffnian,
  title = {Construction of a paired wave function for spinless electrons at filling fraction $\ensuremath{\nu}=2/5$},
  author = {Simon, Steven H. and Rezayi, E. H. and Cooper, N. R. and Berdnikov, I.},
  journal = {Phys. Rev. B},
  volume = {75},
  issue = {7},
  pages = {075317},
  year = {2007},
  publisher = {American Physical Society},
  doi = {10.1103/PhysRevB.75.075317},
  url = {https://link.aps.org/doi/10.1103/PhysRevB.75.075317}
}

@article{Read2009,
  title = {Conformal invariance of chiral edge theories},
  author = {Read, N.},
  journal = {Phys. Rev. B},
  volume = {79},
  issue = {24},
  pages = {245304},
  year = {2009},
  publisher = {American Physical Society},
  doi = {10.1103/PhysRevB.79.245304},
  url = {https://link.aps.org/doi/10.1103/PhysRevB.79.245304}
}

@article{Jolicoeur2014,
  title = {Absence of a gap in the Gaffnian state},
  author = {Jolicoeur, Thierry and Mizusaki, Takahiro and Lecheminant, Philippe},
  journal = {Phys. Rev. B},
  volume = {90},
  issue = {7},
  pages = {075116},
  year = {2014},
  publisher = {American Physical Society},
  doi = {10.1103/PhysRevB.90.075116},
  url = {https://link.aps.org/doi/10.1103/PhysRevB.90.075116}
}

@article{Freedman2002,
  title = {A modular functor which is universal for quantum computation},
  author = {Freedman, Michael H. and Larsen, Michael and Wang, Zhenghan},
  journal = {Communications in Mathematical Physics},
  volume = {227},
  number = {3},
  pages = {605--622},
  year = {2002},
  doi = {10.1007/s002200200645},
  url = {https://doi.org/10.1007/s002200200645}
}

@article{Mong2017,
  title = {Fibonacci anyons and charge density order in the 12/5 and 13/5 quantum Hall plateaus},
  author = {Mong, Roger S. K. and Zaletel, Michael P. and Pollmann, Frank and Papi\'c, Zlatko},
  journal = {Phys. Rev. B},
  volume = {95},
  issue = {11},
  pages = {115136},
  year = {2017},
  publisher = {American Physical Society},
  doi = {10.1103/PhysRevB.95.115136},
  url = {https://link.aps.org/doi/10.1103/PhysRevB.95.115136}
}

@article{BalramBarkeshliRudner2019,
  title = {Parton construction of particle-hole-conjugate Read-Rezayi parafermion fractional quantum Hall states and beyond},
  author = {Balram, Ajit C. and Barkeshli, Maissam and Rudner, Mark S.},
  journal = {Phys. Rev. B},
  volume = {99},
  issue = {24},
  pages = {241108},
  year = {2019},
  publisher = {American Physical Society},
  doi = {10.1103/PhysRevB.99.241108},
  url = {https://link.aps.org/doi/10.1103/PhysRevB.99.241108}
}

@article{RegnaultBernevigHaldane2009,
  title = {Topological Entanglement and Clustering of Jain Hierarchy States},
  author = {Regnault, N. and Bernevig, B. Andrei and Haldane, F. D. M.},
  journal = {Phys. Rev. Lett.},
  volume = {103},
  issue = {1},
  pages = {016801},
  year = {2009},
  publisher = {American Physical Society},
  doi = {10.1103/PhysRevLett.103.016801},
  url = {https://link.aps.org/doi/10.1103/PhysRevLett.103.016801}
}

@article{Estienne2015,
  title = {Correlation Lengths and Topological Entanglement Entropies of Unitary and Nonunitary Fractional Quantum Hall Wave Functions},
  author = {Estienne, B. and Regnault, N. and Bernevig, B. A.},
  journal = {Phys. Rev. Lett.},
  volume = {114},
  issue = {18},
  pages = {186801},
  year = {2015},
  publisher = {American Physical Society},
  doi = {10.1103/PhysRevLett.114.186801},
  url = {https://link.aps.org/doi/10.1103/PhysRevLett.114.186801}
}

@article{RezayiRead2009,
  title = {Non-Abelian quantized Hall states of electrons at filling factors 12/5 and 13/5 in the first excited Landau level},
  author = {Rezayi, E. H. and Read, N.},
  journal = {Phys. Rev. B},
  volume = {79},
  issue = {7},
  pages = {075306},
  year = {2009},
  publisher = {American Physical Society},
  doi = {10.1103/PhysRevB.79.075306},
  url = {https://link.aps.org/doi/10.1103/PhysRevB.79.075306}
}

@article{Xia2004,
  title = {Electron Correlation in the Second Landau Level: A Competition Between Many Nearly Degenerate Quantum Phases},
  author = {Xia, J. S. and Pan, W. and Vicente, C. L. and Adams, E. D. and Sullivan, N. S. and Stormer, H. L. and Tsui, D. C. and Pfeiffer, L. N. and Baldwin, K. W. and West, K. W.},
  journal = {Phys. Rev. Lett.},
  volume = {93},
  issue = {17},
  pages = {176809},
  year = {2004},
  publisher = {American Physical Society},
  doi = {10.1103/PhysRevLett.93.176809},
  url = {https://link.aps.org/doi/10.1103/PhysRevLett.93.176809}
}

@article{YutushuiMross2020,
  title = {Large-scale simulations of particle-hole-symmetric Pfaffian trial wave functions},
  author = {Yutushui, Mykhailo and Mross, David F.},
  journal = {Phys. Rev. B},
  volume = {102},
  issue = {19},
  pages = {195153},
  numpages = {13},
  year = {2020},
  month = {Nov},
  publisher = {American Physical Society},
  doi = {10.1103/PhysRevB.102.195153},
  url = {https://link.aps.org/doi/10.1103/PhysRevB.102.195153}
}

@article{Bennett1976,
  author  = {Bennett, Charles H.},
  title   = {Efficient estimation of free energy differences from {Monte Carlo} data},
  journal = {J. Comput. Phys.},
  volume  = {22},
  pages   = {245--268},
  year    = {1976},
  doi     = {10.1016/0021-9991(76)90078-4}
}

@article{MengWong1996,
  author  = {Meng, Xiao-Li and Wong, Wing Hung},
  title   = {Simulating ratios of normalizing constants via a simple identity: a theoretical exploration},
  journal = {Statistica Sinica},
  volume  = {6},
  pages   = {831--860},
  year    = {1996}
}

@article{Srivastava2015,
  author  = {Srivastava, Ajit and Sidler, Meinrad and Allain, Adrien V. and
             Lembke, Dominik S. and Kis, Andras and Imamo{\u{g}}lu, A.},
  title   = {Optically active quantum dots in monolayer {WSe$_2$}},
  journal = {Nature Nanotechnology},
  year    = {2015},
  volume  = {10},
  pages   = {491--496},
  doi     = {10.1038/nnano.2015.60}
}

@article{He2015,
  author  = {He, Yu-Ming and Clark, Genevieve and Schaibley, John R. and
             He, Yu and Chen, Ming-Cheng and Wei, Yu-Jia and Ding, Xing and
             Zhang, Qiang and Yao, Wang and Xu, Xiaodong and Lu, Chao-Yang
             and Pan, Jian-Wei},
  title   = {Single quantum emitters in monolayer semiconductors},
  journal = {Nature Nanotechnology},
  year    = {2015},
  volume  = {10},
  pages   = {497--502},
  doi     = {10.1038/nnano.2015.75}
}

@article{Koperski2015,
  author  = {Koperski, M. and Nogajewski, K. and Arora, A. and Cherkez, V.
             and Mallet, P. and Veuillen, J.-Y. and Marcus, J. and
             Kossacki, P. and Potemski, M.},
  title   = {Single photon emitters in exfoliated {WSe$_2$} structures},
  journal = {Nature Nanotechnology},
  year    = {2015},
  volume  = {10},
  pages   = {503--506},
  doi     = {10.1038/nnano.2015.67}
}

@article{Chakraborty2015,
  author  = {Chakraborty, Chitraleema and Kinnischtzke, Laura and
             Goodfellow, Kenneth M. and Beams, Ryan and Vamivakas, A. Nick},
  title   = {Voltage-controlled quantum light from an atomically thin semiconductor},
  journal = {Nature Nanotechnology},
  year    = {2015},
  volume  = {10},
  pages   = {507--511},
  doi     = {10.1038/nnano.2015.79}
}

@misc{Li2021,
  author        = {Li, Weijie and Devenica, Luka M. and Zhang, Jin and
                   Zhang, Yang and Lu, Xin and Watanabe, Kenji and
                   Taniguchi, Takashi and Rubio, Angel and Srivastava, Ajit},
  title         = {Local sensing of correlated electrons in dual-moir{\'e} heterostructures using dipolar excitons},
  year          = {2021},
  eprint        = {2111.09440},
  archivePrefix = {arXiv},
}

@misc{Lyu2026,
  author        = {Lyu, Bosai and Vento, Valeria and Fausten, Ludivine and
                   Su{\'a}rez-Forero, Daniel and Domi, Klevis and
                   Watanabe, Kenji and Taniguchi, Takashi and
                   Morpurgo, Alberto and Gaponenko, Iaroslav and
                   Paruch, Patrycja and Srivastava, Ajit},
  title         = {Super-resolution control of individual two-dimensional
                   quantum emitters},
  year          = {2026},
  eprint        = {2608.28574v2},
  archivePrefix = {arXiv},
}

@unpublished{Ma2026,
  author = {Ma, X. and Dydnia{\'n}ski, A. and Motruk, J. and Menzel, F. and James, J. and Watanabe, K. and Taniguchi, T. and Claassen, M. and Srivastava, A. and Smole{\'n}ski, T.},
  title  = {Full counting statistics of light-induced criticality in a {Chern} ferromagnet},
  note   = {to appear},
  year   = {2026}
}

\newpage
\clearpage
\begin{appendix}
\onecolumngrid
	\begin{center}
		\textbf{\large --- Supplementary Material ---\\Probing three-body correlations in a quantum Hall fluid}\\
		\medskip
		\text{Sahana Das, Glenn Wagner, Tomasz Smoleński, Ajit Srivastava, Titus Neupert}
	\end{center}
	
		\setcounter{equation}{0}
	\setcounter{table}{0}
	\setcounter{page}{1}
	\makeatletter
	\renewcommand{\bibnumfmt}[1]{[S#1]}

\section{Model wavefunctions}
\label{app:wavefunctions}

We consider the FQH system to be electrons with number density $n$ confined to a disk in a large perpendicular magnetic field $B$. The magnetic field allows for the definition of a length scale $\ell_B=\sqrt{\hbar/(eB)}$, known as the magnetic length. The filling factor of the electrons is $\nu=2\pi n\ell_B^2$. One can write the $N$-body wavefunction in the disk geometry in terms of the complex electron coordinates $z_i=x_i+iy_i$. The two-body correlator is 
\begin{equation}
    g_2(z_1,z_2) \;\propto\; \int \prod_{i=3}^N d^2z_i \, |\Psi(z_1,\dots,z_N)|^2,
\end{equation}
and the three-body correlator is 
\begin{equation}
    g_3(z_1,z_2,z_3) \;\propto\; \int \prod_{i=4}^N d^2z_i \, |\Psi(z_1,\dots,z_N)|^2.
\end{equation}

All numerical work is carried out on the Haldane sphere of radius $R$ pierced by $2Q$ flux quanta, to which the disk wavefunctions are transferred by stereographic projection. Using spinor coordinates $u=\cos(\theta/2)e^{i\phi/2}$ and $v=\sin(\theta/2)e^{-i\phi/2}$, planar pair factors $z_i-z_j$ are replaced by $J_{ij}=u_iv_j-u_jv_i$, with the appropriate single-particle factors absorbed into the spherical wavefunction. We denote the monopole harmonics by $Y_{Q,l,m}(\Omega)$, where $\Omega=(\theta,\phi)$. Since $|J_{ij}|=\sin(\gamma_{ij}/2)\simeq r_{ij}/2R$, with $\gamma_{ij}$ the angular separation and $r_{ij}=R\gamma_{ij}$ the geodesic distance, this substitution preserves the short-distance powers before LLL projection. The lowest Landau level contains $2Q+1$ orbitals, with total flux $2Q=\nu^{-1}N-\mathcal S$, where $\mathcal S$ is the shift (Table~\ref{tab:exponents}).

The Laughlin wavefunction at filling $\nu=1/m$ is
\begin{equation}
\Psi_{\mathrm{L}}(z_1,\ldots,z_N)=\prod_{i<j}(z_i-z_j)^m e^{-\sum_i|z_i|^2/4\ell_B^2},
\end{equation}
and is the exact ground state of a two-body pseudopotential Hamiltonian. $m$ needs to be odd to have a fermionic state. The Laughlin wavefunction has $\lim_{r\to0}\alpha_2(r)=2m$ and $\lim_{r\to0}\alpha_3(r)=6m$ and hence $\lim_{r\to0}\beta_3(r)=0$. This shows that the three-particle suppression is entirely accounted for by the pairwise correlations.
On the other hand, the Moore--Read wavefunction at filling $\nu=1/m$ is
\begin{equation}
\Psi_{\mathrm{MR}}=\mathrm{Pf}\Big(\frac{1}{z_i-z_j}\Big)\prod_{i<j}(z_i-z_j)^m e^{-\sum_i|z_i|^2/4\ell_B^2},
\end{equation}
and is the zero-energy state of a three-body pseudopotential Hamiltonian. $m$ needs to be even to have a fermionic state. The Moore--Read wavefunction has $\lim_{r\to0}\alpha_2(r)=2(m-1)$ and, on the equilateral configuration, $\lim_{r\to0}\alpha_3(r)=6m$ and hence $\lim_{r\to0}\beta_3(r)=6$. This shows that the function does have three-particle clustering.

The PH-Pfaffian and anti-Pfaffian states at $\nu=1/2$ with shifts $\mathcal S=1$ and $\mathcal{S}= -1$ respectively, both for even $N$, are constructed using the paired composite-fermion wavefunctions of Yutushui and Mross~\cite{YutushuiMross2020},
\begin{equation}
\Psi_{\mathrm{PH\text{-}Pf}}=\mathcal P_{\mathrm{LLL}} \left[\mathrm{Pf}\Big(\frac{1}{\bar z_i-\bar z_j}\Big) \prod_{i<j}(z_i-z_j)^2\right]e^{-\sum_i|z_i|^2/4\ell_B^2},
\end{equation}
\begin{equation}
\Psi_{\mathrm{aPf}}=\mathcal P_{\mathrm{LLL}} \left[\mathrm{Pf}\Big(\frac{z_i-z_j}{(\bar z_i-\bar z_j)^2}\Big) \prod_{i<j}(z_i-z_j)^2\right]e^{-\sum_i|z_i|^2/4\ell_B^2}.
\end{equation}
Unlike the Laughlin and Moore--Read states, the antiholomorphic pair factors take these wavefunctions out of the lowest Landau level, and we use the pairwise LLL projection of Ref.~\cite{YutushuiMross2020}.  The anti-Pfaffian is also constructed independently by particle--hole conjugating the Moore--Read state in the occupation basis.

In the composite-fermion construction, two vortices are attached to each electron, giving an effective flux $2Q^*=2Q-2(N-1)$, at which the composite fermions occupy $\Lambda$ levels~\cite{Jain1989composite}. We project to the lowest Landau level using the Jain–Kamilla scheme~\cite{JK}.

The composite Fermi liquid (CFL) at $\nu=1/2$, with shift $\mathcal S=2$ and $Q^*=0$ is described on the sphere by the Rezayi–Read wavefunction~\cite{RezayiRead1994},
\begin{equation}
\Psi_{\mathrm{CFL}}=\mathcal P_{\mathrm{LLL}}\left[\det\left(Y_{0,l,m}(\Omega_i)\right)\prod_{i<j}J_{ij}^{2}\right].
\end{equation}
The shells $l=0,\ldots,L-1$, with $L=\lfloor\sqrt{N}\rfloor$, are completely filled, and the remaining $N-L^2$ composite fermions occupy the next shell symmetrically about $m=0$, so that $L_z=0$. Since open-shell determinants are not rotationally invariant, their correlators are averaged over the orientation of the state.

The Jain state at $\nu=2/5$, with shift $\mathcal S=4$ and even $N\ge4$, is
\begin{equation}
\Psi_{\mathrm{Jain}}=\mathcal P_{\mathrm{LLL}}\left[\det\left(Y_{Q^*,l,m}(\Omega_i)\right)\prod_{i<j}J_{ij}^{2}\right],
\end{equation}
where the two lowest $\Lambda$ levels, $l=Q^*$ and $Q^*+1$, are completely filled at $2Q^*=N/2-2$.

The Gaffnian at $\nu=2/5$, with shift $\mathcal S=4$ and even $N$, is the exact zero-energy state of a three-body Hamiltonian~\cite{Simon2007Gaffnian},
\begin{equation}
\Psi_{\mathrm{Gaff}}=\sum_{A,B}\left[\prod_{a\in A,\ b\in B}\frac{1}{z_a-z_b}\; \mathrm{perm}\Big(\frac{1}{z_a-z_b}\Big)\right]\prod_{i<j}(z_i-z_j)^3\, e^{-\sum_i|z_i|^2/4\ell_B^2},
\end{equation}
where the sum runs over all divisions of the electrons into two groups $A$ and $B$ of $N/2$ each. The apparent poles are cancelled by the Jastrow factor, leaving a polynomial wavefunction.

The Read--Rezayi state at $\nu=3/5$ is constructed by splitting the electrons
into three different clusters indexed by $a$, each with the same number of
particles (i.e.~the state is defined for a particle number which is divisible
by 3)~\cite{RR}.  The wavefunction is
\begin{equation}
\Psi_{\mathrm{RR}}^{k=3}
=
\mathrm{Sym}
\left[
\prod_{a=1}^{3}
\prod_{\substack{i<j\\ i,j\in a}}
(z_i-z_j)^2
\right]
\prod_{i<j}(z_i-z_j),
\end{equation}
where the Gaussian factor is implicit and $\mathrm{Sym}$ denotes symmetrization
over the possible assignments of the particles into the three clusters.
Equivalently, $\Psi_{\mathrm{RR}}^{k=3}$ is the fermionic Jack polynomial with
$\alpha=-4$~\cite{Bernevig2008}, just as the Moore--Read state is the one with $\alpha=-3$.

The anti-Read--Rezayi (anti-RR$_3$) state at $\nu=2/5$, with shift $\mathcal S=-2$, is the particle--hole conjugate of $\Psi_{\mathrm{RR}}^{k=3}$. We obtain it by expanding $\Psi_{\mathrm{RR}}^{k=3}$ for $N_{\mathrm{RR}}=\frac32N+3$ electrons at $2Q=\frac52N+2$ in the occupation basis using its Jack coefficients, and exchanging occupied and empty orbitals, which leaves $N$ electrons at the same flux.  The exact anti-Pfaffian is obtained in the same way from the Moore--Read state.  We also consider the parton wavefunction~\cite{BalramBarkeshliRudner2019}
\begin{equation}
\Psi_{\bar2^31^4}=\mathcal P_{\mathrm{LLL}}\left[\big(\Phi_2^*\big)^3 \prod_{i<j}(z_i-z_j)^4\right]e^{-\sum_i|z_i|^2/4\ell_B^2},
\end{equation}
where $\Phi_2^*$ is the complex conjugate of the Slater determinant of two filled Landau levels, projected with the Jain--Kamilla scheme.  It lies in the same universality class as the anti-RR$_3$ state but is a different microscopic wavefunction, so comparing the two tests the sensitivity of the correlations to the microscopic wavefunction within that class.

\section{Short-distance scaling of two- and three-body correlators}

We consider the many-body wavefunction in the disk geometry, $\Psi(z_1,\dots,z_N)$. The two-body correlator is 
\begin{equation}
    g_2(z_1,z_2) \;\propto\; \int \prod_{i=3}^N d^2z_i \, |\Psi(z_1,\dots,z_N)|^2,
\end{equation}
and the three-body correlator is 
\begin{equation}
    g_3(z_1,z_2,z_3) \;\propto\; \int \prod_{i=4}^N d^2z_i \, |\Psi(z_1,\dots,z_N)|^2.
\end{equation}
For the fermionic Laughlin state at filling $\nu=1/m$ with odd $m$, the pseudopotential Hamiltonian is
\begin{equation}
    H_{\mathrm{L}} = \sum_{i<j} \sum_{\substack{L=1,3,\ldots,m-2}} V_L\,\mathcal{P}_{ij}(L), \qquad V_L>0,
    \label{eq:Laughlin_H}
\end{equation}
where $\mathcal{P}_{ij}(L)$ projects the pair $(i,j)$ onto relative angular momentum $L$. So the wavefunction must vanish at least like $\sim (z_i-z_j)^{m-1}$. Due to fermionic/bosonic statistics, we in fact get vanishing $\sim (z_i-z_j)^{m}$ and the wavefunction is
\[
\Psi_{\mathrm{L}}(z_1,\ldots,z_N)=\prod_{i<j}(z_i-z_j)^m e^{-\sum_i|z_i|^2/4\ell_B^2},
\]
the Jastrow factor enforces an $m$th-order zero whenever two coordinates coincide. Hence
\begin{equation}
\Psi_{\mathrm{L}}\xrightarrow{\,z_1\to z_2\,}(z_1-z_2)^m\times\text{(regular)},
\qquad
g_2(r)\propto r^{2m}\quad(r\equiv|z_1-z_2|\to0),
\end{equation}
and for three coordinates brought together homogeneously (all pair separations $\sim r$)
\begin{equation}
\Psi_{\mathrm{L}}\sim r^{3m}\quad\Rightarrow\quad g_3(r)\propto r^{6m}\quad(r\to0).
\end{equation}

For the Moore–Read state at $\nu=1/2$ ($m=2$), the three-body parent Hamiltonian is
\begin{equation}
H_{\mathrm{MR}}=V_3\sum_{i<j<k}\mathcal P_{ijk}^{(3)}, \qquad V_3>0,
\end{equation}
where $\mathcal P_{ijk}^{(3)}$ projects three electrons onto the relative angular momentum $3$ sector.

More generally, the Moore–Read (Pfaffian) wavefunction at $\nu=1/m$
\begin{equation}
\Psi_{\mathrm{MR}}=\mathrm{Pf}\Big(\frac{1}{z_i-z_j}\Big)\prod_{i<j}(z_i-z_j)^m e^{-\sum_i|z_i|^2/4\ell_B^2}
\end{equation}
contains a Pfaffian factor which cancels one power of the Jastrow zero when two particles pair. Thus, in the two‑body short‑distance limit
\begin{equation}
\Psi_{\mathrm{MR}}\xrightarrow{\,z_1\to z_2\,}(z_1-z_2)^{\,m-1}\times\text{(regular)},
\qquad
g_2(r)\propto r^{2(m-1)}\quad(r\to0).
\end{equation}
Similarly, when three particles come together with a generic triangle shape,
\begin{equation}
\Psi_{\mathrm{MR}}\sim r^{3m-1}\quad\Rightarrow\quad g_3(r)\propto r^{6m-2} \quad(r\to0),
\end{equation}
i.e., for a generic triangle the MR probability has two fewer powers of $r$
than Laughlin's $r^{6m}$.  For the equilateral triangle, however, the leading
term vanishes and the MR probability becomes $r^{6m}$, i.e.\ $r^{12}$ for
$m=2$ (see Appendix~\ref{app:MRcluster} for details).  To summarize:
\begin{equation}
\begin{aligned}
\text{Laughlin }(m=1,\nu=1):\qquad &g_2\propto r^{2},\quad g_3\propto r^{6},\\
\text{Moore--Read } (m=2,\nu=\tfrac12):\qquad &g_2\propto r^2,\quad g_3\propto r^{10}\ (\text{generic}),\ \ r^{12}\ (\text{equilateral}).
\end{aligned}
\end{equation}
So while $g_2$ has the same small distance behavior for the $\nu=1$ Laughlin state and the $\nu=1/2$ MR state, $g_3$ has a different short-distance behavior, allowing for these states to be distinguished. In particular, for the Laughlin state $g_3\sim [g_2]^3$, while for the MR state, $g_3$ vanishes faster than that. 

\section{Moore--Read clustering}
 \label{app:MRcluster}
The bosonic/fermionic Moore--Read state at filling $\nu = 1/m$ is
\begin{equation}
	\Psi_{\rm MR}(z_1,\dots,z_N) \;=\; \Pf\left(\frac{1}{z_i-z_j}\right)\prod_{i<j}(z_i-z_j)^m\, e^{-\sum_i |z_i|^2/4\ell_B^2},
\end{equation}
where the Pfaffian is over the antisymmetric matrix $A_{ij}=1/(z_i-z_j)$. We want the short-distance behavior of the (distinct-point) three-body density correlator
\begin{equation}
	\langle \rho(z_1)\rho(z_2)\rho(z_3)\rangle
\end{equation}
when $z_1,z_2,z_3$ are all close to a common point $z_0$ on length scales much smaller than $\ell_B$.
Throughout this appendix, we use $z_{ij}\equiv z_i-z_j$ and consider distinct particle coordinates.
 
\subsection{Warm-up: two-particle clustering}
 
As $z_i \to z_j$ with all other particles far away, the Laplace/minor expansion of the Pfaffian isolates the term in which $i,j$ pair directly:
\begin{equation}
	\Pf \left(\frac{1}{z_k-z_l}\right) \xrightarrow{z_i\to z_j} \frac{1}{z_{ij}}\times\big(\text{Pfaffian of remaining } N-2 \text{ particles}\big).
\end{equation}

Combined with the Jastrow factor $(z_{ij})^m$, the wavefunction behaves as $\Psi \sim (z_{ij})^{m-1}$, so
\begin{equation}
	\langle \rho\rho\rangle \;\sim\; |z_{ij}|^{2(m-1)},
\end{equation}
one power weaker than the Laughlin result $|z_{ij}|^{2m}$ -- the fingerprint of $p$-wave pairing.
 
\subsection{Three-particle clustering: general triangle}
 
Now let $z_1,z_2,z_3\to z_0$ together, with the remaining $N-3$ particles far away. Because $3$ is odd, every term in the Pfaffian's pairing sum must send exactly \emph{one} of $\{1,2,3\}$ to pair with a distant particle, while the other two pair with each other. Summing the three such contributions (choosing which particle pairs outward), with the correct relative Pfaffian signs, gives the exact leading behavior
\begin{equation}
	\Pf \left(\frac{1}{z_i-z_j}\right)\bigg|_{1,2,3\to z_0}
	\;\approx\; F(z_0)\,\frac{z_{12}^2+z_{12}z_{23}+z_{23}^2}{z_{12}\,z_{23}\,z_{13}},
	\label{eq:pfexpand}
\end{equation}
where $F(z_0)$ is a smooth, finite amplitude fixed by the other $N-3$ particles (essentially the reduced Pfaffian with the cluster replaced by a single particle at $z_0$). The numerator
\begin{equation}
	Q(z_{12},z_{23}) \;\equiv\; z_{12}^2+z_{12}z_{23}+z_{23}^2
\end{equation}
is manifestly symmetric under the $S_3$ permutations of $\{1,2,3\}$ (up to sign conventions absorbed into $F$), as it must be.
 
Multiplying \eqref{eq:pfexpand} by the Jastrow factor $(z_{12}z_{13}z_{23})^m$,
\begin{equation}
	\Psi_{\rm MR}\Big|_{1,2,3\to z_0} \;\sim\; Q(z_{12},z_{23})\,\big(z_{12}z_{13}z_{23}\big)^{m-1}\times \Psi_{N-2}(z_0,z_4,\dots,z_N).
	\label{eq:psicluster}
\end{equation}
 
Squaring \eqref{eq:psicluster} and integrating over the remaining coordinates gives the density correlator,
\begin{equation}
	\boxed{\;\langle \rho(z_1)\rho(z_2)\rho(z_3)\rangle \;\sim\; |Q(z_{12},z_{23})|^2 \prod_{i<j\in\{1,2,3\}} |z_{ij}|^{2(m-1)} \times \left(\text{smooth density factor at } z_0 \right).}
	\label{eq:main}
\end{equation}
 
\subsection*{Scaling with overall triangle size}
 
Write $z_i - z_0 = \lambda\, \hat z_i$ for fixed shape $\hat z_i$ and overall scale $\lambda\to 0$. Since $Q$ is degree $2$ and homogeneous in $z_{12},z_{23}$,
\begin{equation}
	\langle\rho\rho\rho\rangle \;\sim\; \lambda^{4}\cdot\lambda^{6(m-1)} \;=\; \lambda^{6m-2}.
\end{equation}
This is \emph{two extra powers of suppression} beyond the naive expectation from treating the three pairs independently ($\lambda^{3(m-1)}=\lambda^{3m-3}$). This extra vanishing is the exact statement that Moore--Read is annihilated by the three-body $\delta$-function pseudopotential and not by any two-body interaction: pairs may approach freely (beyond ordinary Jastrow repulsion), but bringing a genuine \emph{third} particle into the cluster costs additional powers of $\lambda$.
 
Note also that \eqref{eq:main} does \emph{not} factorize into a product of pairwise power laws (unlike Laughlin, where $|\Psi|^2 = \prod_{i<j}|z_{ij}|^{2m}$ exactly): the factor $|Q(z_{12},z_{23})|^2$ is an irreducibly three-body object. This non-factorizability is itself a signature of the underlying non-Abelian/paired structure.
 
\subsection{Special case: the equilateral triangle}
 
Now specialize to the symmetric configuration
\begin{equation}
	z_1 = r,\qquad z_2 = r\,e^{2\pi i/3},\qquad z_3 = r\,e^{-2\pi i/3}, \qquad \omega \equiv e^{2\pi i /3},
\end{equation}
i.e.\ an equilateral triangle of ``radius'' $r$ centered at the origin. Then
\begin{equation}
	z_{12} = r(1-\omega), \qquad z_{23} = r(\omega-\omega^2) = r\,\omega(1-\omega),
\end{equation}
so that
\begin{equation}
	\frac{z_{12}}{z_{23}} = \frac{1}{\omega} = \omega^2.
\end{equation}
Since $\omega^2$ is a root of $x^2+x+1=0$, we get \emph{exactly}
\begin{equation}
	Q(z_{12},z_{23}) = z_{23}^2\left[\left(\frac{z_{12}}{z_{23}}\right)^2+\frac{z_{12}}{z_{23}}+1\right] = z_{23}^2\,(\omega^4+\omega^2+1) = 0.
\end{equation}
 
\textbf{The leading three-body term vanishes identically on the equilateral configuration.} This is not a coincidence of this particular labeling: $Q(z_{12},z_{23})=0$ precisely when $z_{12}/z_{23}$ is a primitive cube root of unity, which is exactly the condition for $\{z_1,z_2,z_3\}$ to form an equilateral triangle (for \emph{any} choice of overall size, orientation, and center, and independent of which vertex is labeled $1,2,3$).
 
\paragraph{Consequence.} At exactly the symmetric point, the leading-order estimate \eqref{eq:main} is not merely small but \emph{zero}, so the true short-distance behavior of $\langle\rho\rho\rho\rangle$ along the equilateral configuration is controlled by the first non-vanishing subleading term in the Pfaffian expansion \eqref{eq:pfexpand} (i.e.\ the first correction beyond the strict $z_1,z_2,z_3\to z_0$ limit, or equivalently the first term in an expansion of $F(z_0)$ and the neglected higher terms in the minor expansion). Generically this pushes the vanishing power up from $\lambda^{6m-2}$ to $\lambda^{6m-2+2} = \lambda^{6m}$ along that particular ray in configuration space, since $Q$ vanishes to first order in $(z_{12}/z_{23}-\omega^2)$ and the next term in its Taylor expansion around the equilateral point is generically quadratic in the deviation.
 
\paragraph{Physical reading.} The three-body correlator is most strongly suppressed precisely for the maximally symmetric (equilateral) triangular configuration, and less suppressed for generic (scalene) triangle shapes of the same overall size $\lambda$. This is consistent with the pairing picture: the equilateral configuration has no preferred ``pair,'' so it is the configuration \emph{least} compatible with the underlying $p$-wave pairing structure, and correspondingly the most strongly excluded by the wavefunction.

\section{Measurement details}

Each emitter $i$, located at $\mathbf{r}_i$ in the sensor layer, reports a signal $s_i(t)$ (an energy shift or an emission rate) that responds linearly to the local electron density of the adjacent quantum Hall layer,
\begin{equation}
s_i(t) = \bar{s}_i + \chi_i\, \delta\hat{n}(\mathbf{r}_i, t) + \xi_i(t), \qquad
\delta\hat{n}(\mathbf{r}, t) \equiv \hat{n}(\mathbf{r}, t) - \bar{n},
\label{eq:1}
\end{equation}
where $\chi_i$ is the (emitter-specific) transduction coefficient and $\xi_i(t)$ is emitter-local noise (shot noise, spectral diffusion, detector dark counts) with $\langle \xi_i \rangle = 0$.

\subsection{Individual calibration removes $\chi_i$}

We do not assume $\chi_i$ is common across emitters: each sits in its own local dielectric and strain environment and can couple to the sensed layer with a different strength. Each $\chi_i$ is instead calibrated independently, in situ, by recording $s_i$ against a controlled, known change of the mean density in the QH layer (e.g.\ a gate-voltage sweep across a filling-factor plateau, exactly as already required for a single sensor \cite{Popert2022}). This yields a per-emitter calibration curve $ds_i/dn|_{\mathbf{r}_i} \equiv \chi_i$, so that the calibrated fluctuation signal
\begin{equation}
\hat{n}_i(t) \equiv \frac{s_i(t) - \bar{s}_i}{\chi_i} = \delta\hat{n}(\mathbf{r}_i, t) + \frac{\xi_i(t)}{\chi_i}
\label{eq:2}
\end{equation}
is, up to noise, a direct read-out of the density fluctuation at $\mathbf{r}_i$, with no cross-emitter assumption left in the transduction step. All correlators below are built from these calibrated signals $\hat{n}_i(t)$, not the raw $s_i(t)$.

\subsection{Two- and three-point correlators}

For two calibrated signals, cross-correlating at delay $\tau$,
\begin{equation}
C_{ij}(\tau) \equiv \langle \delta\hat{n}_i(t)\, \delta\hat{n}_j(t+\tau) \rangle
= \langle \delta\hat{n}(\mathbf{r}_i, 0)\, \delta\hat{n}(\mathbf{r}_j, \tau) \rangle + \big[\text{noise cross-terms}\big].
\label{eq:3}
\end{equation}
At zero delay (Sec.~\ref{sec:zerodelay}) this is the equal-time pair correlator,
\begin{equation}
C_{ij}(0) = \bar{n}^2 \Big[ g_2(\mathbf{r}_i, \mathbf{r}_j) - 1 \Big],
\label{eq:4}
\end{equation}
and analogously the raw (uncentered) triple coincidence of three calibrated signals gives the equal-time three-point correlator,
\begin{equation}
C_{ijk}(0,0) \equiv \langle \delta\hat{n}_i\, \delta\hat{n}_j\, \delta\hat{n}_k \rangle_{t=0}
= \bar{n}^3 \Big[ g_3(\mathbf{r}_i, \mathbf{r}_j, \mathbf{r}_k) - g_2(ij) - g_2(ik) - g_2(jk) + 2 \Big].
\label{eq:5}
\end{equation}

\subsubsection{Why the noise terms drop out}

Write $\delta\hat{n}_i = \delta\hat{n}_i + \eta_i$ with $\eta_i \equiv \xi_i/\chi_i$ and expand the triple product. Every cross-term contains at least one factor of either (i) a lone noise variable $\eta_i$, or (ii) a lone matter fluctuation $\delta\hat{n}_k$, uncontracted with anything correlated to it. Two physically motivated independence assumptions kill all such terms:

\begin{description}
\item[(N1) Noise is local to the emitter.] $\eta_i$ arises from the emitter's own photophysics and the detection chain (shot noise, dark counts, local spectral diffusion), not from the electron liquid, so $\eta_i$ is statistically independent of $\delta\hat{n}_j$ for any $j$, including $j = i$.
\item[(N2) Noise is uncorrelated between distinct emitters.] Different emitters sit at different locations, are read out through effectively independent channels, and have independent local noise mechanisms, so $\langle \eta_i \eta_j \rangle = 0$ for $i \neq j$.
\end{description}

Under (N1)--(N2), and using $\langle \delta\hat{n}_k \rangle = \langle \eta_k \rangle = 0$:
\begin{itemize}
\item Terms linear in a single variable, e.g.\ $\langle \eta_i \delta\hat{n}_j \delta\hat{n}_k \rangle = \langle \eta_i \rangle \langle \delta\hat{n}_j \delta\hat{n}_k \rangle = 0$ under (N1) alone --- $\eta_i$ factors out and has zero mean.
\item Terms with two noise factors and one matter factor, e.g.\ $\langle \eta_i \eta_j \delta\hat{n}_k \rangle = \langle \eta_i \eta_j \rangle \langle \delta\hat{n}_k \rangle = 0$: this vanishes because $\langle \delta\hat{n}_k \rangle = 0$ by definition of a fluctuation, regardless of whether $\eta_i, \eta_j$ are correlated with each other.
\item The pure noise term $\langle \eta_i \eta_j \eta_k \rangle = 0$ under (N2), since at least one pair among $i,j,k$ is mutually independent with zero mean.
\end{itemize}

So $C_{ijk}(0,0) = \langle \delta\hat{n}_i \delta\hat{n}_j \delta\hat{n}_k \rangle$ exactly, with no residual noise floor, provided (N1)--(N2) hold.

\paragraph{Where this can fail.} A common-mode fluctuation shared by all emitters --- e.g.\ a fluctuating excitation laser power, a shared voltage reference, or correlated timing jitter from a shared clock --- violates (N2) and would survive as a spurious contribution to $C_{ijk}$ (and $C_{ij}$) even after individual $\chi_i$ calibration. This should be checked for and, if present, subtracted or referenced out (e.g.\ by monitoring a common-mode channel and regressing it out of each $\hat{n}_i(t)$ before correlating).

\subsection{What ``zero delay'' means in practice}
\label{sec:zerodelay}

The correlator $C_{ij}(\tau)$ is not literally evaluated at a mathematical point $\tau = 0$; it is accumulated in a finite time bin $\tau_{\text{bin}}$ set by the experiment. Identifying that binned value with the equal-time ground-state correlator $g_2(\mathbf{r}_i, \mathbf{r}_j)$ used in the Monte Carlo is legitimate only in a window
\begin{equation}
\tau_{\text{resp}} \lesssim \tau_{\text{bin}} \ll \frac{\hbar}{\Delta},
\label{eq:6}
\end{equation}
where:
\begin{itemize}
\item $\hbar/\Delta$ is the dynamical time scale over which the density correlator itself evolves under the QH liquid's own Hamiltonian, set by the neutral excitation gap $\Delta$ (magnetoroton/edge-mode gap). Only for $\tau \ll \hbar/\Delta$ has the correlator not yet decayed or oscillated away from its static, ground-state value; for $\tau \gtrsim \hbar/\Delta$, $C_{ij}(\tau)$ instead probes the dynamical structure factor and eventually its long-time (uncorrelated) value.
\item $\tau_{\text{resp}}$ is the intrinsic response time of the measurement chain --- whichever is slower between the emitter's own relaxation/dephasing time and the detector's timing resolution. $\tau_{\text{bin}}$ cannot be made shorter than this without losing signal-to-noise, since narrower bins simply chop counts without adding information faster than the apparatus can resolve it.
\end{itemize}

Equation~\eqref{eq:6} is thus both a definition (what counts as ``zero'') and a consistency check: a valid measurement requires an experimental regime where a window exists between $\tau_{\text{resp}}$ and $\hbar/\Delta$ at all.

\paragraph{A genuine tension worth flagging.} If the signal $s_i$ is read out spectrally (an emission-energy shift, as opposed to a photon-arrival-time correlation as in Hanbury Brown--Twiss setups), there is an intrinsic trade-off: resolving an energy shift to precision $\delta E$ requires an integration time $\tau_{\text{bin}} \gtrsim \hbar/\delta E$, while satisfying Eq.~\eqref{eq:6} wants $\tau_{\text{bin}}$ as short as possible relative to $\hbar/\Delta$. For gaps of order $\Delta \sim 0.1$--$1\ \text{meV}$ (typical graphene FQH gaps in the few-tesla range), $\hbar/\Delta$ is of order picoseconds, which can be comparable to or shorter than realistic spectral integration times. This tension --- not merely detector jitter --- is the practical bottleneck for a spectrally-read-out version of the zero-delay measurement, and is a genuine open question for the experimental realization rather than a solved problem.

\paragraph{Thermal contamination.} Equation~\eqref{eq:6} identifies $C_{ij}(0)$ with the ground-state correlator only if thermal occupation of neutral excitations is negligible, i.e.\ $k_B T \ll \Delta$. This is a separate condition from Eq.~\eqref{eq:6} (one is about the measurement window, the other about the state being probed) and should be checked together with it.

\subsection{The $R_3$ ratio: a second, independent role}

Beyond removing $\chi_i$ (Sec.~2) and noise (Sec.~3.1), forming the normalized ratio
\begin{equation}
R_3(\mathbf{r}_i, \mathbf{r}_j, \mathbf{r}_k) \equiv
\frac{g_3(\mathbf{r}_i, \mathbf{r}_j, \mathbf{r}_k)}{g_2(\mathbf{r}_i, \mathbf{r}_j)\, g_2(\mathbf{r}_i, \mathbf{r}_k)\, g_2(\mathbf{r}_j, \mathbf{r}_k)}
\label{eq:7}
\end{equation}
directly from the calibrated, raw (uncentered) moments serves a distinct purpose: it cancels the overall power of $\bar{n}$ (which may be imperfectly known or slowly drifting) and isolates the genuine, non-factorizable three-body content from the trivial part of $g_3$ that would already be present for a product state built purely out of pairwise correlations.

\begin{figure}
    \centering
    \includegraphics[width=\linewidth]{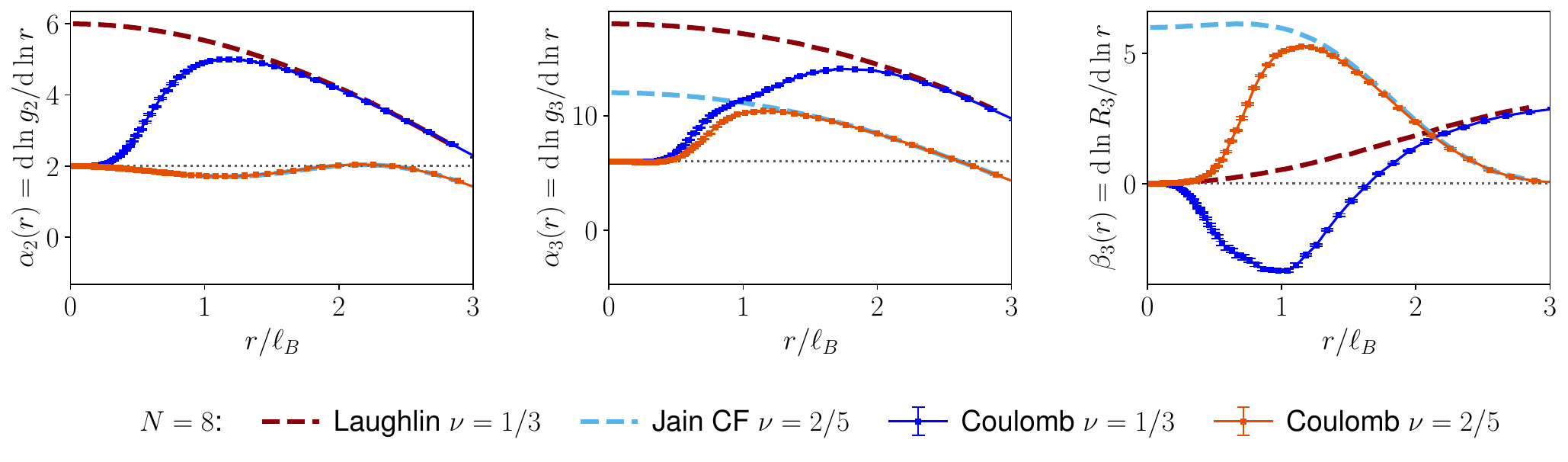}
    \caption{\textbf{Scale-dependent exponents $\alpha_2$, $\alpha_3$ and $\beta_3$ for $N=8$.} Solid curves are the exact Coulomb ground states, and dashed curves are the model wavefunctions at the same filling, all evaluated on equilateral triangles; dotted lines mark the filled-level values $(\alpha_2,\alpha_3,\beta_3)=(2,6,0)$. At $\nu=2/5$, $\alpha_2$ stays near its kinematic value while $\alpha_3$ rises strongly, giving a large positive $\beta_3$ that approaches the Jain CF behavior around $r\sim\ell_B$. At $\nu=1/3$ both rise, but $\alpha_3<3\alpha_2$ across the crossover: the pair correlations develop faster than the triplet correlations, so $\beta_3<0$.}
    \label{fig:ed_alphabeta}
\end{figure}

\section{Details of the Monte Carlo computation}
\label{app:mc-details}

\subsection{Sampling and conditional density}

As in Sec.~\ref{sec:mc}, we fix one electron at the north pole to compute $g_2$, and in addition a second electron at $\Omega_2(r)$ to compute $g_3$. The remaining $N-1$ or $N-2$ electrons are sampled with the Metropolis algorithm, and we refer to the two cases as the one-pinned and the two-pinned chain. A trial position $\Omega_i'$ is chosen uniformly within an angular distance $\delta$ of $\Omega_i$, and it is accepted with probability 
$$P_{\rm acc}=\min[1,|\Psi(\ldots,\Omega_i',\ldots)|^2/ |\Psi(\ldots,\Omega_i,\ldots)|^2].$$ 
The range $\delta$ is adjusted during thermalization and then held fixed during measurement. 

For a saved configuration, choose a free electron $i$ and denote the positions of all other electrons, including the pinned ones, by $Y_i$. We define
\begin{equation}
D_i(Y_i)=\int\!\mathrm dA_i\,|\Psi(\Omega_i,Y_i)|^2, \qquad
p_i(\Omega\mid Y_i)= \frac{|\Psi(\Omega_i=\Omega,Y_i)|^2}{D_i(Y_i)}.
\label{eq:app-conditional}
\end{equation}
Here $\Omega$ is only a test position. Evaluating $p_i$ does not change the stored position of electron $i$ and requires no Metropolis acceptance test. If $\mathcal Z$ denotes the normalization of the corresponding pinned ensemble, the marginal density of $Y_i$ is $D_i(Y_i)/\mathcal Z$. Hence
\begin{equation}
\left\langle p_i(\Omega\mid Y_i)\right\rangle = \int\!\mathrm dY_i\, \frac{D_i(Y_i)}{\mathcal Z} \frac{|\Psi(\Omega,Y_i)|^2}{D_i(Y_i)} =
\frac{1}{\mathcal Z}\int\!\mathrm dY_i\, |\Psi(\Omega,Y_i)|^2.
\label{eq:app-marginal-identity}
\end{equation}
where the integrals run over the free electrons in $Y_i$. Thus, averaging $p_i$ gives the same density as a histogram of electron positions. A histogram, however, receives a count only when an electron happens to lie in a given bin, which is rare at small $r$, whereas $p_i$ gives a value at every chosen $\Omega$ for every saved configuration.

At fixed $Y_i$, the dependence on $\Omega_i$ belongs to the finite LLL basis,
\begin{equation}
\Psi(\Omega_i=\Omega,Y_i) = \sum_{m=-Q}^{Q}A_m^{(i)}(Y_i)\phi_m(\Omega).
\label{eq:app-LLL-expansion}
\end{equation}
The monopole harmonics are normalized with respect to solid angle. Since $\mathrm dA=R^2\mathrm d\Omega$, orthogonality gives
\begin{equation}
D_i(Y_i)=R^2\sum_m|A_m^{(i)}(Y_i)|^2, \qquad
p_i(\Omega\mid Y_i)= \frac{|\sum_m A_m^{(i)}\phi_m(\Omega)|^2} {R^2\sum_m|A_m^{(i)}|^2}.
\label{eq:app-finite-normalization}
\end{equation}
Thus, the conditional normalization is obtained from a finite sum rather than an additional Monte Carlo integral.

For real-space states, the $A_m^{(i)}$ are obtained from a discrete Fourier transform of the complex wavefunction evaluated at $2Q+1$ equally spaced points on a latitude circle, accounting for the known polar dependence of the monopole harmonics. These points determine all $2Q+1$ azimuthal modes in the LLL. For Fock-space states, the many-body coefficients are input data, while the conditional $A_m^{(i)}$ are obtained by expanding the Slater determinants along the row of electron $i$, with the cofactors evaluated using QR decomposition. For these states, these $A_m^{(i)}$ are also used in the Metropolis acceptance ratio.

\subsection{$g_2$ and $\alpha_2$ from the one-pinned chain}

For the one-pinned chain, the azimuthal integral in the estimator for $g_2$ can be performed before the Monte Carlo average. The terms with $m\ne m'$ vanish, giving
\begin{equation}
\int_0^{2\pi}\frac{\mathrm d\phi}{2\pi}\, p_i(\theta,\phi\mid Y_i) = \frac{\sum_m|A_m^{(i)}|^2|\phi_m(\theta,0)|^2}{R^2\sum_m|A_m^{(i)}|^2}.
\label{eq:app-azimuthal}
\end{equation}
Summing over the $N-1$ free electrons and averaging gives
\begin{equation}
g_2(r)=\frac{1}{\bar\rho} \left\langle \sum_{i=2}^{N} \int_0^{2\pi}\frac{\mathrm d\phi}{2\pi}\, p_i(r/R,\phi\mid Y_i) \right\rangle_1.
\label{eq:app-g2}
\end{equation}
In this ensemble, $r$ is a test radius and is not the position of a pinned electron. Equation~\eqref{eq:app-azimuthal} can therefore be evaluated at $(1-\epsilon)r$, $r$, and $(1+\epsilon)r$ using the same configurations. It follows that
\begin{equation}
\alpha_2(r)= \frac{\ln[g_2((1+\epsilon)r)/g_2((1-\epsilon)r)]}{\ln[(1+\epsilon)/(1-\epsilon)]}.
\label{eq:app-alpha2}
\end{equation}

\subsection{$g_3$ and $\alpha_3$ from the two-pinned chain}

For a central separation $r$, the two-pinned chain samples
\begin{equation}
\pi_{2,r}(\Omega_3,\ldots,\Omega_N) = \frac{|\Psi(\Omega_1,\Omega_2(r),\Omega_3,\ldots,\Omega_N)|^2 }{\mathcal Z_2(r)},
\label{eq:app-two-pinned}
\end{equation}
and a separate chain is used for each $r$. For a free electron $i\geq3$, let $Y_i$ now denote the positions of the other free electrons and define the central conditional normalization
\begin{equation}
D_{i,r}(Y_i) = \int\!\mathrm dA_i\, |\Psi(\Omega_1,\Omega_2(r),\Omega_i,Y_i)|^2.
\label{eq:app-central-D}
\end{equation}
Evaluating Eq.~\eqref{eq:app-conditional} at the two mirror-related third vertices $\Omega_3^\sigma(r,q)$ of Eq.~\eqref{eq:triangle} gives
\begin{equation} g_3(r,q) = \frac{g_2(r)}{2\bar\rho} \left\langle \sum_{\sigma=\pm}\sum_{i=3}^{N} \frac{|\Psi(\Omega_1,\Omega_2(r), \Omega_i=\Omega_3^\sigma(r,q),Y_i)|^2}{D_{i,r}(Y_i)} \right\rangle_{2,r}.
\label{eq:app-g3}
\end{equation}
The factor $g_2(r)$ converts the conditional density of the third electron into the full three-particle correlation.

For $\alpha_3$, the whole triangle must be scaled. Let $s=1\pm\epsilon$ and replace
\begin{equation}
\Omega_2(r)\longrightarrow\Omega_2(sr), \qquad \Omega_3^\sigma(r,q)\longrightarrow\Omega_3^\sigma(sr,q).
\end{equation}
The Markov chain remains pinned at the central separation $r$, and the shifted coordinates enter only through the weight
\begin{equation}
W_{i,s}^\sigma(Y_i) = \frac{|\Psi(\Omega_1,\Omega_2(sr), \Omega_i=\Omega_3^\sigma(sr,q),Y_i)|^2}{D_{i,r}(Y_i)}.
\label{eq:app-common-probe}
\end{equation}
Although the numerator changes with $s$, no new sampling is required. After the current position of electron $i$ is integrated out, the central chain samples $Y_i$ with marginal density
\begin{equation}
P_{i,r}(Y_i) = \frac{D_{i,r}(Y_i)}{\mathcal Z_2(r)}.
\end{equation}
Consequently,
\begin{align} 
\left\langle W_{i,s}^\sigma\right\rangle_{2,r} &=
\int\!\mathrm dY_i\, \frac{D_{i,r}(Y_i)}{\mathcal Z_2(r)} \frac{|\Psi(\Omega_1,\Omega_2(sr), \Omega_3^\sigma(sr,q),Y_i)|^2}{D_{i,r}(Y_i)} \notag\\
&=
\frac{\mathcal Z_3^\sigma(sr,q)}{\mathcal Z_2(r)},
\label{eq:app-central-cancellation}
\end{align}
where $\mathcal Z_3^\sigma$ denotes the numerator integrated over the remaining free coordinates. The factor $D_{i,r}$ cancels, so this identity holds for any $s$ and the central chain can be reused.

Defining
\begin{equation}
F_s(r,q) = \frac12 \left\langle \sum_{\sigma=\pm}\sum_{i=3}^{N}W_{i,s}^\sigma \right\rangle_{2,r},
\label{eq:app-Fs}
\end{equation}
we obtain
\begin{equation}
g_3(sr,q) = \frac{g_2(r)}{\bar\rho}F_s(r,q), \qquad 
\alpha_3(r,q) = \frac{\ln[F_{1+\epsilon}(r,q)/F_{1-\epsilon}(r,q)]}{\ln[(1+\epsilon)/(1-\epsilon)]}.
\label{eq:app-alpha3}
\end{equation}
Here $g_2(r)\propto\mathcal Z_2(r)$ cancels the factor $1/\mathcal Z_2(r)$ in $F_s$, so that $g_3(sr,q)$ is the correlation of the scaled triangle. Since $g_2(r)$ is the same for both values of $s$, it drops out of $\alpha_3$.

For the particle--hole conjugated RR$_3$ Jack state, the weights in Eqs.~\eqref{eq:app-g2} and \eqref{eq:app-g3} have long tails. For this state we combine the chains with $n$ and $n+1$ pinned electrons using Bennett's acceptance-ratio estimator~\cite{Bennett1976,MengWong1996}, which changes only the estimate of the normalization ratio and not the definitions above. Errors are obtained by a jackknife over blocks of sweeps from independent replicas, with $g_2$, $g_3$, $R_3$ and the exponents recomputed in every jackknife sample.

\end{appendix}

\end{document}